%% file: main.tex
\documentclass[sigconf]{acmart}

\AtBeginDocument{%
  }
\setcopyright{acmlicensed}
\copyrightyear{2018}
\acmYear{2018}
\acmDOI{XXXXXXX.XXXXXXX}
\acmConference[Conference acronym 'XX]{Make sure to enter the correct
  conference title from your rights confirmation email}{June 03--05,
  2018}{Woodstock, NY}
\acmISBN{978-1-4503-XXXX-X/2018/06}

\usepackage{soul}
\usepackage[normalem]{ulem}
\usepackage{balance}
\usepackage{subcaption}
\usepackage{graphicx}

\usepackage{xcolor}
\usepackage{listings}
\usepackage[linesnumbered,ruled]{algorithm2e}

\usepackage[toc,page]{appendix}

\definecolor{mygreen}{HTML}{C1FF87}
\definecolor{myblue}{HTML}{5FF5FF}

\makeatletter
\newcommand*\lsthl[1]{
  {\let\lst@ifwhitespace\iffalse\lst@OutputLostSpace}%
  \def\lst@OutputBox##1{%
    \rlap{\kern-.25pt\smash{\textcolor{#1}{%
      \vrule width\dimexpr\wd##1+.5pt\relax height\ht\strutbox depth\dp\strutbox}}}%
    \lst@alloverstyle{\box##1}}}
\makeatother

\lstdefinestyle{sqlstyle}{
    language=SQL,
    basicstyle=\ttfamily\scriptsize,
    keywordstyle=\color{blue},
    commentstyle=\color{gray},
    stringstyle=\color{red!70!black},
    columns=fullflexible,
    keepspaces=true,
    showstringspaces=false,
    breaklines=true,
    breakatwhitespace=false,
    frame=single,
    xleftmargin=0pt,
    xrightmargin=0pt
}

\lstdefinestyle{cppstyle}{
    language=C++,
    basicstyle=\ttfamily\scriptsize,
    keywordstyle=\color{blue},
    commentstyle=\color{gray},
    stringstyle=\color{red!70!black},
    columns=fullflexible,
    keepspaces=true,
    showstringspaces=false,
    breaklines=true,
    breakatwhitespace=false,
    frame=single,
    xleftmargin=0pt,
    xrightmargin=0pt,
    moredelim=**[is][\lsthl{mygreen}]{<g>}{</g>},
    moredelim=**[is][\lsthl{myblue}]{<y>}{</y>},
}

\newcommand{\smartpara}[1]{\noindent \textbf{#1.}}

\newcommand{\tool}{\textsc{JITHub}}
\newcommand{\AQPHub}{\textsc{AQPHub}}
\newcommand{\statcol}{\textsc{StatCol}}

\begin{document}
\title{\tool{}: An Adaptive, Low-Latency, and Portable Query Compilation Framework}

\author{Pei Mu}
\orcid{0000-0003-2781-8032}
\affiliation{
  \institution{University of Edinburgh}
  \city{}
  \country{United Kingdom}
}
\email{pei.mu@ed.ac.uk}

\author{Bita Asoodeh}
\orcid{0009-0007-8835-2746}
\affiliation{
  \institution{University of Edinburgh}
  \city{}
  \country{United Kingdom}
}
\email{bita.asoodeh@ed.ac.uk}

\author{Antonio Barbalace}
\orcid{0000-0003-1641-0779}
\affiliation{
  \institution{University of Edinburgh}
  \city{}
  \country{United Kingdom}
}
\email{antonio.barbalace@ed.ac.uk}

\author{Anderson Chaves Carniel}
\orcid{0000-0002-8297-9894}
\affiliation{
  \institution{Huawei Technologies Research \& \\ Development (UK) Limited}
  \city{}
  \country{United Kingdom}
}
\email{anderson.chaves.carniel@huawei.com}

\author{Amir Shaikhha}
\orcid{0000-0002-9062-759X}
\affiliation{
  \institution{TU Darmstadt, hessian.AI, University of Edinburgh}
  \city{}
  \country{Germany, United Kingdom}
}
\email{amir.shaikhha@tu-darmstadt.de}

\renewcommand{\shortauthors}{Mu et al.}

\begin{abstract}
Compiling database queries into compact and efficient machine code yields excellent performance. However, query compilation still suffers from three limitations: (1) 
machine code is specialized to a static plan with inaccurate cardinality estimation, (2) heavy query compilation overhead often exceeds the query execution time and hinders opportunities for dynamic plan adjustments during runtime, and (3) query compilers are tightly coupled to their host engine, causing significant system complexity in implementing them for different DBMSs. 
To address these challenges, we propose \tool{}, a portable framework that uses runtime statistics to optimize query compilation adaptively while reducing compilation latency.
To demonstrate portability, we integrate \tool{} with two widely used DBMS engines, DuckDB and PostgreSQL, and evaluate it on the Join Order Benchmark (JOB) and the Decision Support Benchmark (DSB). \tool{} speeds up PostgreSQL by $3.05\times$ on JOB and $1.65\times$ on DSB, and DuckDB by $2.05\times$ on JOB and $1.08\times$ on DSB, demonstrating the effectiveness of \tool{} in accelerating query execution while amortizing the compilation overhead.
\end{abstract}





\maketitle


\input{introduction}
\input{back_ground}

\input{design}
\input{adaptive_query_compilation}
\input{compilation_latency_amortize}
\input{portable_gradual_query_compiler}
\input{evaluation}
\input{related_work}
\input{conclusion}



\balance


\bibliographystyle{ACM-Reference-Format}
\bibliography{sample}

\input{appendix}

\end{document}

%% file: introduction.tex
\section{Introduction}

The increasing prevalence of complex queries with multiple joins and massive, diverse data necessitates efficient query processing techniques. 
Classical query optimization relies on estimated statistics, and these estimates become increasingly inaccurate as query complexity grows with more joins, skewed data, and correlated predicates, leading to suboptimal execution plans.

Over the last decade, data-centric query compilers with just-in-time (JIT) compilation techniques~\cite{shaikhha2016architect, neumann2011efficiently} have been proposed for high-performance query execution. Query compilation translates queries into native code at runtime, eliminating interpretation overhead, enabling data-type specialization, and reducing the number of CPU instructions executed. This lets the DBMS engine generate more efficient machine code at the cost of compilation time overhead, especially for complex queries~\cite{menon2020permutable, funke2022low}.



However, query JIT compilation comes with three main issues.
First, existing query compilers generate machine code based on the static query plan, missing opportunities to specialize code using actual runtime statistics, including value ranges, cardinalities, distinct counts, etc.
Second, even if we design a dynamic query re-compilation system based on more precise runtime information, JIT compilation overhead will be the dominant cost in the end-to-end query latency. State-of-the-art (SOTA) query compilers offer partial solutions to reduce compilation latency, such as Umbra~\cite{neumann2020umbra, kersten2021tidy}, but require significant engineering effort and come at the expense of portability and reusability. PostgreSQL~\cite{butterstein2016precision}, as another partial solution, compiles only expressions to save compilation time but misses many opportunities for execution improvements.
Third, a dynamic query compiler requires fundamental re-architecting of database systems. This usually requires substantial engineering effort for each engine because of its specific data structures, APIs, internal storage format, memory management, and execution model. These engine-related specifications make the dynamic query compiler non-portable and non-reusable across different DBMS engines.

To address these challenges, we propose a novel, portable architecture that lets DBMSs benefit from runtime-guided query JIT optimization while hiding compilation overhead. 
Our main insight comes from co-designing JIT compilation and adaptive query processing (AQP). Building on plan-based AQP, we decompose a complex query into sub-queries and collect fresh statistics from each sub-query's execution at runtime. 

This design solves all three issues as follows. First, AQP collects fresh runtime statistics, which it uses to dynamically optimize and compile each sub-query. Second, we can hide the compilation latency by pipelining sub-query compilation with execution and achieve a higher cache hit rate at the sub-query level. Third, we can integrate this technique with existing DBMSs without re-implementing everything from scratch for different DBMSs.

\smartpara{Core Contributions} In particular, we propose \tool{}, a portable query compilation framework with runtime-guided adaptive optimization and code generation that supports multiple DBMS engines as backends, based on the idea of fully leveraging sub-query runtime statistics from AQP. We make the following \emph{key contributions}:
\begin{itemize}
  \item \textbf{Provide the first adaptive, low-latency, and portable query compilation framework, \tool{}~\footnote{https://github.com/PeiMu/JITHub},} that co-designs the plan-based AQP with JIT compilation (Section~\ref{section:design});
  \item \textbf{Accelerate query execution adaptively} by leveraging runtime statistics provided by plan-based AQP to guide JIT optimization and code generation with up to $1.51\times$ execution speedup (Section~\ref{section:adaptive-compilation});
  \item \textbf{Reduce compilation latency} by pipelining the compilation and execution of sub-queries generated by plan-based AQP and exploiting sub-query-level caching, contributing up to a $1.29\times$ reduction in compilation time with the default compiler backend, while speculative JIT hurts performance and the default configuration disables it (Section~\ref{section:compilation-amortize});
  \item \textbf{Enable portable DBMS integration} with a fallback mechanism upon JIT failure, while requiring only around $2K$ lines of code (LoC) through a lightweight engine-agnostic compiler and bidirectional columnar storage (Section~\ref{section:portable-compiler});
  \item \textbf{Demonstrate end-to-end speedups on two DBMS engines across different benchmarks.} \tool{} accelerates PostgreSQL by $3.05\times$ on JOB and $1.65\times$ on DSB, and DuckDB by $2.05\times$ on JOB and $1.08\times$ on DSB in total end-to-end runtime, including execution and compilation (Section~\ref{section:eval}).
\end{itemize}



%% file: back_ground.tex
\begin{figure}[!t]
 \centering
 \begin{subfigure}[t]{0.31\columnwidth} 
  \centering 
  \includegraphics[width=\linewidth]{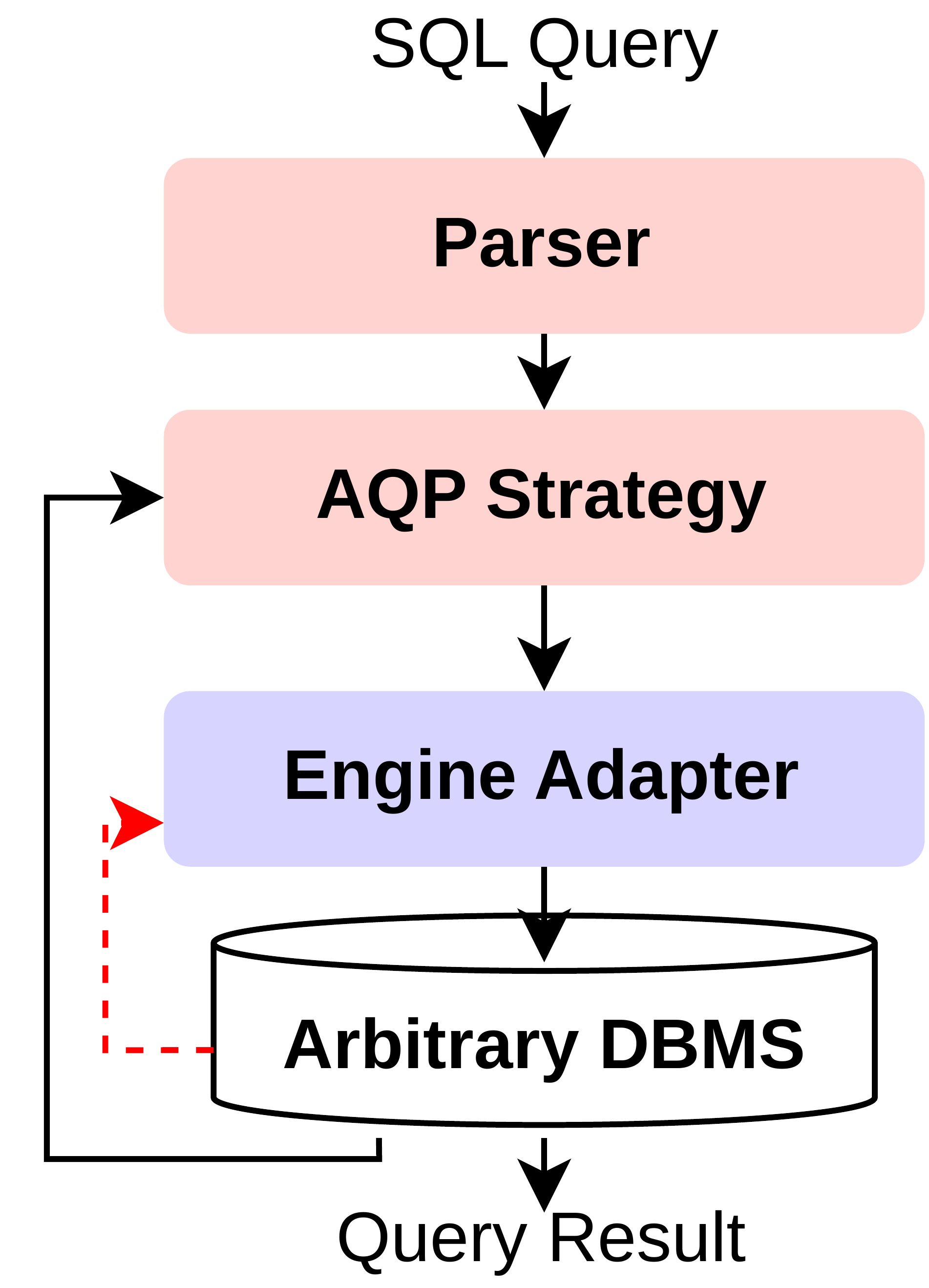} 
  \caption{\AQPHub{}} 
  \label{fig:AQPHub_arch} 
 \end{subfigure} 
 \hfill 
 \begin{subfigure}[t]{0.68\columnwidth} 
  \centering 
  \includegraphics[width=\linewidth]{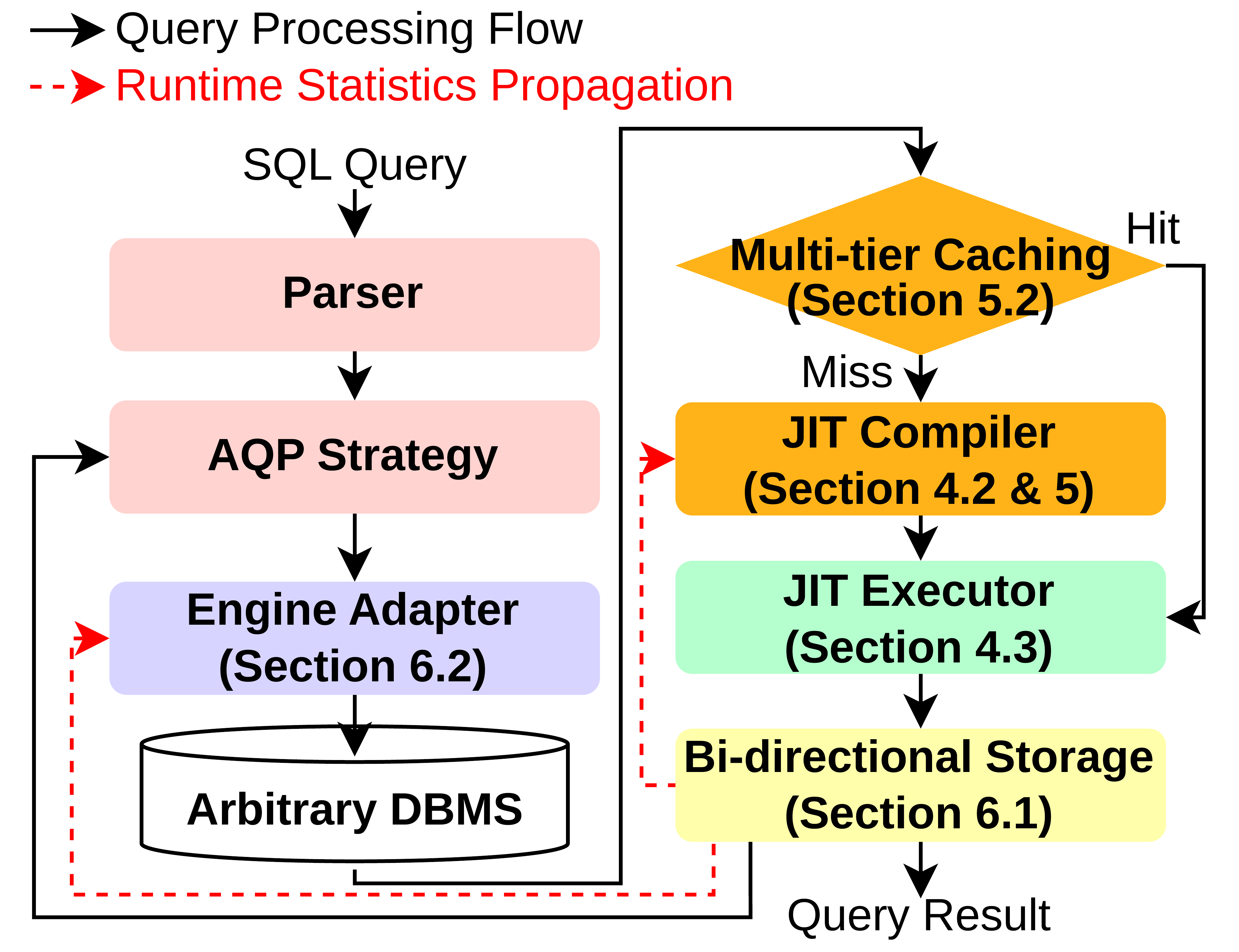} 
  \caption{\tool{}} 
  \label{fig:arch} 
 \end{subfigure} 
 \caption{Architecture comparison between \AQPHub{} and \tool{}. \tool{} reuses the parser and AQP strategy from \AQPHub{} and extends the engine adapter by extracting the physical plan from the external DBMS instead of executing the query in it. Then \tool{} designs JIT-related modules and the bi-directional storage.
 The red dashed lines show the runtime statistics propagation.} 
\label{fig:arch_comparison} 
\end{figure}

\section{Background on \AQPHub{}}\label{section:background}
As we discussed earlier, \tool{} co-designs JIT and AQP. \tool{} relies on \AQPHub{}~\cite{mu2026portable}, an open-source middleware for portable AQP.
This section describes the necessary background on \AQPHub{}.

In traditional DBMSs, the optimizer and cost model work together to find the most efficient execution plan using estimated cardinality as input. However, cardinality estimation is often inaccurate~\cite{lan2021survey} and minor errors propagate exponentially through joins, leading to suboptimal and sometimes disastrous plans~\cite{leis2015good}. 
To address this issue, AQP strategies~\cite{deshpande2007adaptive, deshpande2006adaptive, neumann2013taking, karanasos2014dynamically, zhao2023efficient, herlihy2024adaptive, haritsa2024robust, mu2026experiment} have been proposed to refine actual cardinality during execution and optimize the query plan on the fly based on the updated cardinality. 

\AQPHub{}~\cite{mu2026portable} is a SOTA AQP framework with a unified middleware architecture that makes it easy to apply different AQP strategies to arbitrary DBMS engines (cf. Figure~\ref{fig:AQPHub_arch}). \AQPHub{} parses the input SQL query into its internal representation, then applies AQP strategies to generate the next sub-query to execute. For its split strategy, \AQPHub{} first reorders the joins from the smallest to the largest. Then it decomposes the query at pipeline breakers, which are usually the build side of joins.
After that, the \texttt{Engine Adapter} calls external DBMS engines to execute the sub-query and stores the intermediate result in a temporary table for the remaining part of the query. \AQPHub{} collects the actual cardinality of that temporary table and updates it in the external DBMS so the subsequent sub-query can find a better plan based on the refined cardinality.

\tool{} incorporates the design insights of communicating with an external DBMS via SQL for better portability, and reuses the AQP module, including the AQP split strategy, from \AQPHub{}.

%% file: design.tex

\section{AQP and JIT Co-design}\label{section:design}

In this section, we introduce the architecture of \tool{} (cf. Figure~\ref{fig:arch}) and discuss the insights behind it. \tool{} reuses \texttt{Parser} and \texttt{AQP Strategy} from \AQPHub{}, extends \AQPHub{}'s \texttt{Engine Adapter}, and introduces a \texttt{Bi-directional Storage} module and JIT-related modules. First, we describe the \tool{} execution flow in Section~\ref{design:flow}. Then, we explain the decision and benefits of JIT compilation at the granularity of a sub-query in Section~\ref{design:sub-query}. Finally, we explore the integration of \tool{} with existing DBMS engines in Section~\ref{design:integration}.

\subsection{\tool{} Execution Flow}\label{design:flow}
\tool{} follows the AQP mechanism (as mentioned in Section~\ref{section:background}) that splits the input complex query into sub-queries. 
Instead of executing the sub-queries in the external DBMS, like \AQPHub{}, \tool{} extends the \texttt{Engine Adapter} by extracting the optimized plan from the external DBMS.
Then, \tool{} converts the optimized physical plan to the internal \tool{} IR, and the \texttt{Caching Module} checks whether the sub-query can be cached as a previously compiled object from other sub-queries. If so, it jumps to the \texttt{JIT Executor} for actual execution. Otherwise, \tool{} compiles the query plan into an executable object in the \texttt{JIT Compiler} \footnote{The current \tool{} prototype only compiles inner equal joins, filters, projections, base table scans, and final aggregations (i.e., aggregations that produce the query result). For the other operators, \tool{} falls back to the external DBMS's interpretation.}. 
Then, the \texttt{JIT Executor} runs it in \tool{}'s runtime using morsel-driven parallelism~\cite{leis2014morsel} and stores the sub-query's intermediate result in a temporary table in the \texttt{Bi-directional Storage} module. \tool{} collects fresh runtime statistics during execution. The remaining part of the query with the reference to the temporary table is sent back to the \texttt{AQP Strategy} module for generating the next sub-query.

The fresh statistics are consumed for subsequent sub-queries' optimization in the external DBMS via the \texttt{Engine Adapter}, and JIT compilation/execution in \tool{}, as shown by the red dashed lines in Figure~\ref{fig:arch}.
The intermediate result of each sub-query serves as the input for the subsequent sub-query in the form of a temporary table. For sub-queries that \tool{} compilation does not support, they fall back to the interpretation path, thanks to the \texttt{Bi-directional Storage} layer, which also enables usability and portability across different DBMS engines.

\subsection{JIT Compilation at Sub-query Granularity}\label{design:sub-query}
\tool{} leverages the strengths of both AQP and JIT. With AQP, \tool{} decomposes a complex query into sub-queries at materialization points and collects fresh runtime statistics through each sub-query's execution. With JIT compilation, \tool{} translates queries into native code, eliminating interpretation overhead. 

Additionally, \tool{} identifies two synergistic opportunities that neither technique offers alone. 
First, \tool{} executes sub-queries incrementally and fully exploits fresh statistics, including value ranges, cardinalities, and distinct counts, in its JIT compiler to generate specialized code. 
This is not available to whole-query compilation, where all code is generated before any intermediate data is observed. Second, \tool{} compiles at the sub-query level, which is substantially smaller than the whole query. This directly reduces per-unit compilation time and amortizes compilation latency by overlapping the current sub-query's execution with the next sub-query's compilation. Besides, sub-queries from different queries frequently share structural patterns and have a significantly higher chance of cache hits than the whole query.

The key insight of this design is that
the granularity of sub-queries brings fresh runtime statistics for better JIT optimization and a higher chance of intertwining and caching than query-level optimizations can.

\subsection{Integration with Existing DBMSs}\label{design:integration}
Rather than building everything from scratch, \tool{} collaborates with existing DBMS engines by reusing their mature optimizer and cost model through a standard SQL interface. This design makes \tool{} portable across different DBMS engines, as long as they support standard SQL. However, \tool{} has its own runtime and JIT executor. This requires \tool{} to extend \AQPHub{}'s \texttt{Engine Adapter} by extracting the optimized plan from the external DBMS.

To ensure every query executes correctly, \tool{} has a fallback mechanism that triggers whenever a JIT compilation error occurs. \tool{} sends the problematic sub-query to the external DBMS engine for execution and fetches the intermediate result back to \tool{}'s runtime for subsequent sub-query processing. To support this architecture, \tool{} proposes a \texttt{Bi-directional Storage} layer to transmit intermediate results between \tool{}'s runtime and the external DBMS. The \texttt{Bi-directional Storage} uses columnar storage to store base and temporary table data (for intermediate results) for the \texttt{JIT Executor} and collects metadata such as runtime statistics from each sub-query's execution.

%% file: adaptive_query_compilation.tex
\section{Adaptive Query Compilation}\label{section:adaptive-compilation}

In this section, we explain how \tool{} applies adaptive query compilation using runtime statistics with a running example (10c) from JOB, as shown in Figure~\ref{fig:running-example}.
In this running example, \tool{} first splits the original query (cf. Figure~\ref{fig:example-original-query}) into three sub-queries (cf. Figure~\ref{fig:example-subqueries}). We focus on the third sub-query, which covers all JIT optimizations with runtime statistics. Its logical plan is shown in Figure~\ref{fig:example-logical-plan}, where runtime statistics optimizations are applied to the shaded region (the probe side of the hash join). 
We explain the core idea of optimizing with runtime statistics in Algorithm~\ref{fig:example-probe-code}.

We first describe how to collect runtime statistics in Section~\ref{adaptive-compilation:collect-stats}. Then we propose optimizations for using runtime statistics for JIT compilation in Section~\ref{adaptive-compilation:runtime-guided} and during execution in Section~\ref{adaptive-compilation:pre-check}.

\subsection{Runtime Statistics Collection}\label{adaptive-compilation:collect-stats}


\tool{} applies the \textit{statistics collector} (\statcol) nodes~\cite{kabra1998efficient} to scan temporary tables generated by the sub-queries' execution and collect their runtime statistics.
For interpreted execution, AQP methods send refined cardinalities to the DBMS engine's optimizer and produce better plans for subsequent sub-queries.
\tool{} extends this idea to JIT by collecting runtime statistics and value ranges, e.g., \texttt{``temp2.id''} in Figure~\ref{fig:example-logical-plan}, and using them for adaptive compilation.
Because this information can only be obtained at runtime, \tool{} emits it as parameters (variables) in the compiled machine code.
Furthermore, with JIT compilation, \tool{} \textit{fuses}~\cite{shaikhha2018push} \statcol{} nodes into the query pipeline. This removes the pipeline breaker and the intermediate materialization of \statcol{} nodes.

\begin{figure}[!t]
    \centering
    \includegraphics[width=.8\linewidth]{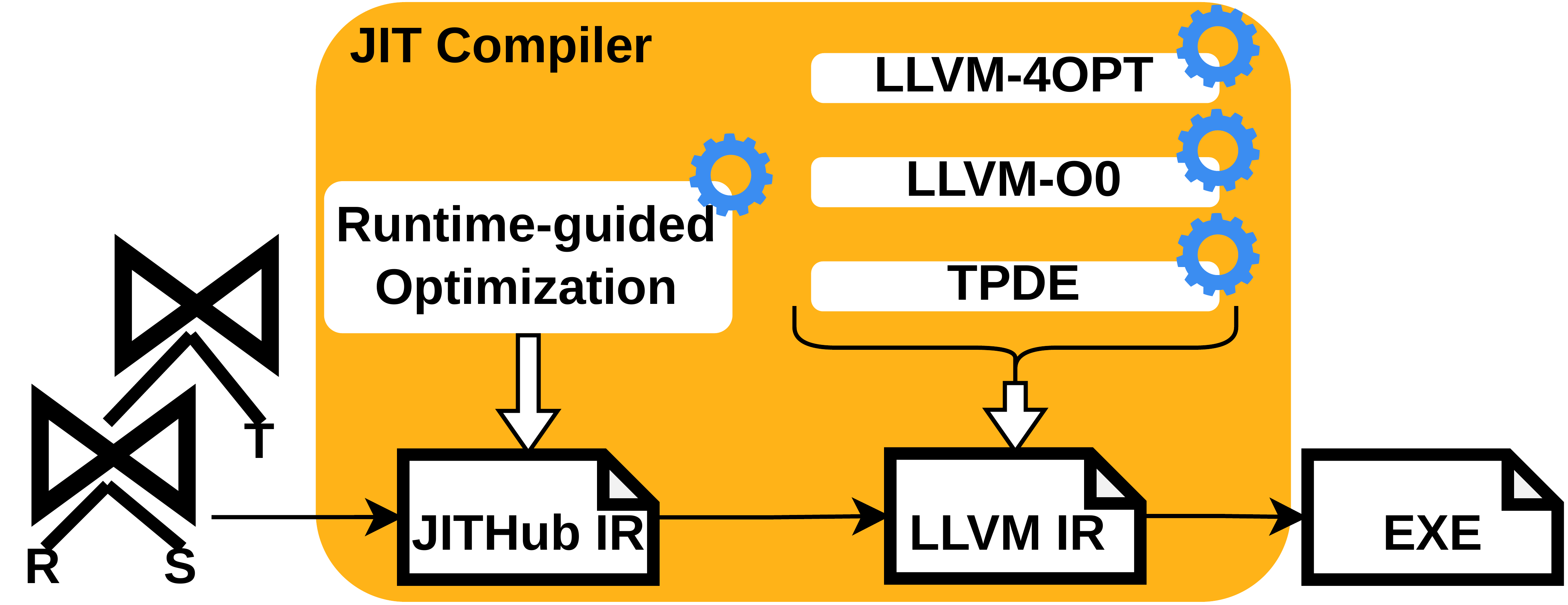}
    \caption{The lowering process of the \texttt{JIT Compiler} in Figure~\ref{fig:arch}. \tool{} first converts the optimized plan to the internal IR, where \tool{} applies the runtime-guided optimization. Then, \tool{} translates the internal IR to \texttt{LLVM IR}, where three optional compiler backends can be used for optimization. Finally, \tool{} uses the \texttt{LLVM} toolchain to generate the executable in-memory object.}
    \label{fig:compile-flow}
\end{figure}

\subsection{Leveraging Runtime Statistics for JIT Compilation}\label{adaptive-compilation:runtime-guided}

We design and implement runtime-statistics-guided optimizations for \tool{}'s JIT compilation, including \texttt{runtime range propagation}, \texttt{per-row guard}, and \texttt{block skip}, using the \statcol{} node described in Section~\ref{adaptive-compilation:collect-stats}. These optimizations are applied to the internal IR of \tool{}~\footnote{In theory, we can apply the same idea to an interpreter. We evaluate the performance comparison in the appendix due to the page limit.}, as shown in Figure~\ref{fig:compile-flow}. 
Then \tool{} specializes them into native code, eliminating the per-tuple virtual function calls and frequent memory accesses of interpreted execution~\cite{neumann2011efficiently}.


\begin{figure}[!t]
    \centering
    \begin{subfigure}[t]{0.39\columnwidth}
        \centering
        \begin{lstlisting}[style=sqlstyle]
SELECT MIN(chn.name), MIN(t.title) 
FROM chn, ci, cn, ct, mc, rt, t 
WHERE ci.note LIKE '%(producer)%' 
  AND cn.country_code = '[us]' 
  AND t.production_year > 1990 
  AND t.id = mc.movie_id 
  AND t.id = ci.movie_id 
  AND ci.movie_id = mc.movie_id 
  AND chn.id = ci.person_role_id 
  AND rt.id = ci.role_id 
  AND cn.id = mc.company_id 
  AND ct.id = mc.company_type_id;\end{lstlisting}
        \caption{Original query.}
        \label{fig:example-original-query}
    \end{subfigure}
    \hfill
    \begin{subfigure}[t]{0.57\columnwidth}
        \centering

        \begin{lstlisting}[style=sqlstyle]
SELECT mc.movie_id, mc.company_type_id 
FROM mc, cn 
WHERE cn.country_code = '[us]' 
  AND cn.id = mc.company_id;\end{lstlisting}

        \vspace{-0.7em}

        \begin{lstlisting}[style=sqlstyle]
SELECT t.title, t.id, temp1.movie_id, temp1.company_type_id 
FROM t, temp1 WHERE t.production_year > 1990 
  AND t.id = temp1.movie_id;\end{lstlisting}

        \vspace{-0.7em}

        \begin{lstlisting}[style=sqlstyle]
SELECT MIN(chn.name), MIN(temp2.title) 
FROM rt, ct, ci, chn, temp2 
WHERE ci.note LIKE '%(producer)%' 
  AND ci.role_id = rt.id 
  AND ci.movie_id = temp2.id 
  AND ct.id = temp2.company_type_id 
  AND chn.id = ci.person_role_id;\end{lstlisting}

        \caption{Three sub-queries by AQP.}
        \label{fig:example-subqueries}
    \end{subfigure}


    \begin{subfigure}[t]{\columnwidth}
        \centering
        \includegraphics[width=\columnwidth]{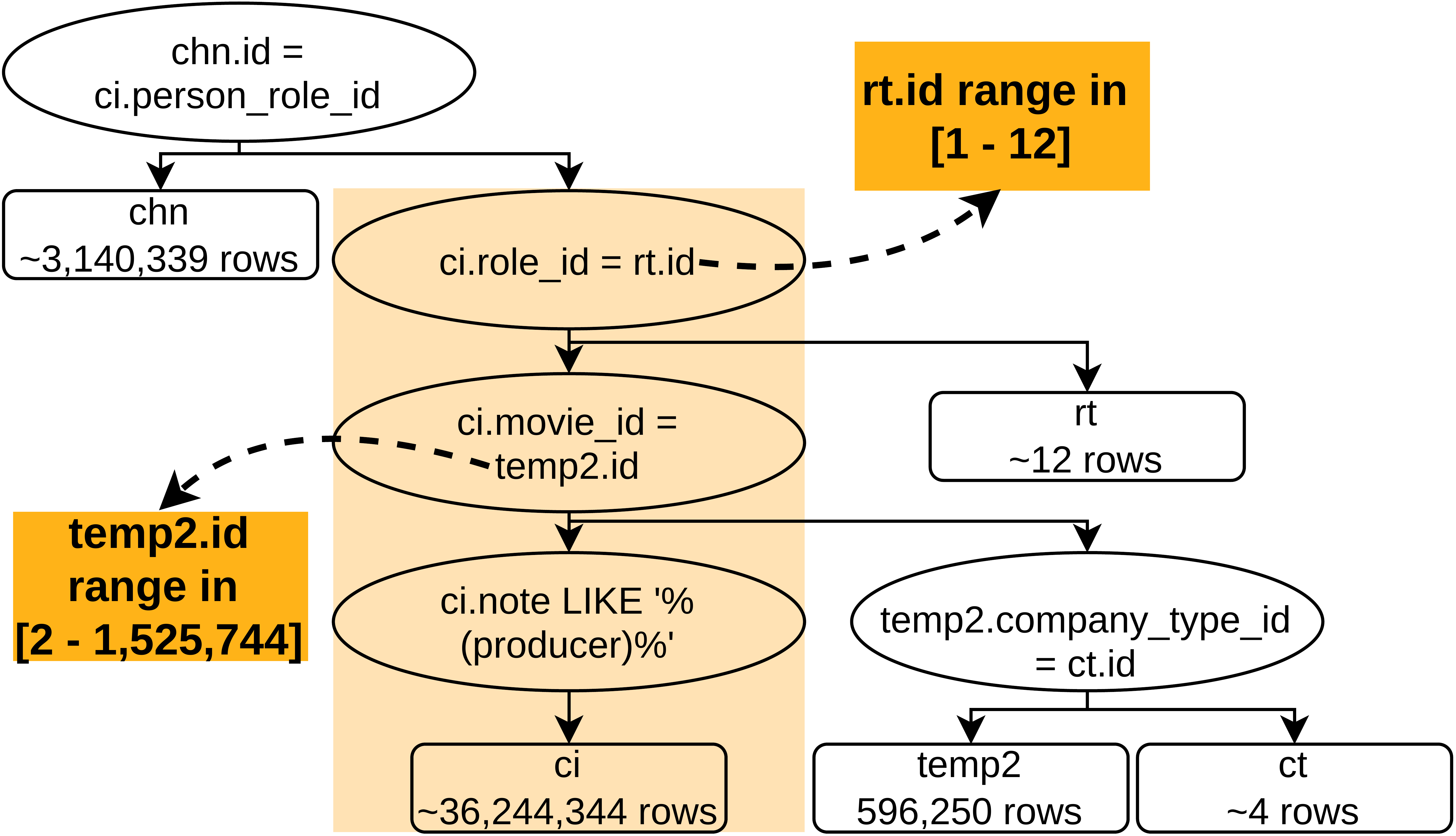}
        \caption{Logical plan of the third sub-query. Dashed arrows indicate the runtime statistics collected during runtime. The shaded part (the probe side of the hash join) in the plan tree is where we apply the optimization with runtime statistics. The table ``temp2'' stores the intermediate result of executing the second sub-query.}
        \label{fig:example-logical-plan}
    \end{subfigure}
    \caption{A running example (10c) from JOB to describe the pipeline of using runtime statistics for JIT optimization.}
    \label{fig:running-example}
\end{figure}

\smartpara{Runtime Range Propagation}
\tool{} generalizes the idea of runtime range propagation~\cite{mu2024cosense} to query compilers by propagating ranges collected by \statcol{}.
\tool{} propagates ranges across sub-queries, whereas classical DBMSs apply a similar technique (e.g., \texttt{`JoinFilterPushdown'} in DuckDB~\cite{duckdb110, duckdb-jfp-pr}) but stop at the materialization boundaries.
Algorithm~\ref{fig:example-probe-code} uses \texttt{``ht\_key\_range''} to represent the build-side key range, which is collected by \statcol{} per hash table and propagated by this optimization.




      

\smartpara{Per-row Guard}
\tool{} skips rows (line 6 in Algorithm~\ref{fig:example-probe-code}) where the foreign key values are outside the build-side key range (the \texttt{``ht\_key\_range''} mentioned above), before the actual hash join probing and expensive filters. 
In practice, \tool{} inserts an if branch for checking ranges. Such an if branch will be compiled into machine code, with slight overhead.
In the running example in Figure~\ref{fig:example-logical-plan}, the range of \texttt{ci.role\_id} is $[1~\texttt{-}~11]$, which lies inside the range of \texttt{rt.id}, which is $[1~\texttt{-}~12]$, so it prunes nothing. However, the range of \texttt{ci.movie\_id} is $[968,504~\texttt{-}~2,190,864]$, which can shrink the probe rows to $[968,504~\texttt{-}~1,525,744]$ based on the build-side range of \texttt{temp2.id}, which is $[2~\texttt{-}~1,525,744]$. This saves a significant number of redundant probes and their associated heavy filters, e.g., the following \texttt{LIKE} expression on \texttt{ci.note}.

\smartpara{Block Skip}
This serves as a coarse-grained guard that complements \texttt{per-row guard} by dividing the dataset into chunks and skipping entire blocks whose min/max values fall outside the build-side key range (line 4 in Algorithm~\ref{fig:example-probe-code}). 
Unlike \texttt{per-row guard}, which loads and compares each element, \texttt{block skip} computes the min/max once per table and discards a disjoint block with only two comparisons.
By default, we set the block size to \texttt{2048}. 

In addition, \tool{} integrates several mature optimization techniques into its compiled pipeline. 
Software prefetching~\cite{menon2017relaxed} issues \texttt{LLVM} prefetch intrinsics for hash table entries and build-side rows, following the group-prefetching model. Projection pruning~\cite{neumann2011efficiently} reduces hash table memory by only materializing build-side columns referenced by downstream operators. Multi-probe chain fusion~\cite{neumann2011efficiently} compiles all probe stages of the hash join into a single function, eliminating the virtual function calls and intermediate materialization between probes of the interpretation execution mode.
These techniques are orthogonal to our runtime-guided optimizations, so we do not describe them in detail.

\begin{algorithm}[t]
\small
\caption{Probe with Runtime-Statistics Optimizations}\label{fig:example-probe-code}
\SetKwFunction{FCall}{RuntimeOptProbe}
\SetKwProg{Fn}{Func}{:}{End Function}
\Fn{\FCall{HashTable ht,\ ProbeColData col\_data}}
{
 ht\_key\_range $\gets$ ValueRange(ht.key)\;
 
 \For{\textbf{each} Block b of 2048 rows $\in$ col\_data}{
  \tcp{OPT: Block Skip}
  \lIf{ValueRange(b) $\cap$ ht\_key\_range $= \emptyset$}{\textbf{continue}}
  
  \For{\textbf{each} row $\in$ b}{
   \tcp{OPT: Per-row Guard}
   \lIf{col\_data[row] $\notin$ ht\_key\_range}{\textbf{continue}}
   \tcp{OPT: Existence Pre-check}
   \lIf{HtCounts(ht) $<$ THRESHOLD \textbf{and not}\\ \ \ \ \ HtContains(ht, col\_data[row])}{\textbf{continue}}
   \tcp{Evaluation of filters}
   EvaluateFilters(row)\;
   \tcp{Actual probe processing}
   ActualProbe(ht, row)\;
  }
 }
}
\end{algorithm}

\subsection{Leveraging Runtime Statistics during Execution}\label{adaptive-compilation:pre-check}
As shown in Algorithm~\ref{fig:example-probe-code}, \tool{} uses a row-at-a-time execution mode, which enables the \texttt{existence pre-check} (lines 7-8 in Algorithm~\ref{fig:example-probe-code}).
Its trigger depends on the build-side hash table size, which is known at runtime. So \tool{} decides whether to apply \texttt{existence pre-check} during execution.

\smartpara{Existence Pre-check}
When the build-side hash table is small, most probe rows are likely misses, and any expensive filter run on such rows before the probe is wasted work. The
\texttt{existence pre-check} optimization performs a lightweight hash-table chain traversal (the \texttt{HtContains} function in line 8 of Algorithm~\ref{fig:example-probe-code}) by returning the first matched key to verify its existence and skipping rows before evaluating heavy filters. However, hash table traversal can repeat the probe when the build-side hash table is large and likely to hit. \tool{} checks the hash table size by the \texttt{HtCounts} function (line 7 in Algorithm~\ref{fig:example-probe-code}) and decides whether to apply the \texttt{existence pre-check} by comparing with a threshold at runtime.

%% file: compilation_latency_amortize.tex
\section{Amortizing Compilation Latency}\label{section:compilation-amortize}

In this section, we explain how \tool{} reduces or hides compilation latency in different ways. First, we describe three compilation backends that \tool{} supports in Section~\ref{compilation-amortize:backend}. After that, we explain our multi-tier caching strategies in Section~\ref{compilation-amortize:cache}. Lastly, we propose a design that interleaves compilation and execution as pipeline stages in Section~\ref{compilation-amortize:intertwine}.


\subsection{Supporting Multiple Compiler Backends}\label{compilation-amortize:backend}

\tool{} provides options for using different compiler backends. At a high level, the \texttt{JIT Compiler} takes the optimized plan as input and generates executable ELF (Executable and Linkable Format) object files as output, as shown in Figure~\ref{fig:compile-flow}. In detail, the \texttt{JIT Compiler} converts the optimized query plan into \tool{}'s internal IR, where it applies the optimizations in Section~\ref{section:adaptive-compilation}. Then, for portability, \tool{} integrates the LLVM~\cite{lattner2004llvm} toolchain by transforming the \tool{} internal IR to LLVM IR and finally compiling it to an executable object. In this process, \tool{} supports three optional compiler backends, including \texttt{LLVM-4OPT}, \texttt{LLVM-O0}, and \texttt{TPDE}~\cite{schwarz2026tpde}. \texttt{LLVM} middle-end passes can optimize compilation well but add huge overhead when run as a full \texttt{O2} pass, making compilation time much longer than interpreted execution time. We pick the four most-used passes from \texttt{O2} optimization as a representation for \texttt{LLVM-4OPT}, including \texttt{InstCombine}, \texttt{Reassociate}, \texttt{GVN} and \texttt{SimplifyCFG}. However, even these four passes do not pay off for some sub-queries. To solve this, \tool{} uses \texttt{LLVM-O0} as an alternative simplified compiler backend, skipping all middle-end optimization passes. \tool{} also integrates the \texttt{TPDE}~\cite{schwarz2026tpde} compilation backend, the latest single-pass compiler backend framework.

\begin{figure}[!t]
 \centering
 \begin{subfigure}[t]{0.48\columnwidth} 
  \centering 
  \begin{lstlisting}[style=sqlstyle] 
-- First Sub-SQL from Query 1a:
SELECT movie_info_idx.movie_id
FROM movie_info_idx, 
        info_type
WHERE info_type.info = 
        'top 250 rank' 
 AND info_type.id = 
        movie_info_idx.info_type_id;
\end{lstlisting} 
  \caption{First sub-SQL from 1a.} 
  \label{fig:1a-sub-sql} 
 \end{subfigure} 
 \hfill 
 \begin{subfigure}[t]{0.48\columnwidth} 
  \centering 
  \begin{lstlisting}[style=cppstyle] 
// First Sub-IR from Query 1a:
<g>Projection</g> [<g>int</g> #(3, <g>1</g>): movie_id]
 -> <g>Inner Join</g> [<g>int</g> #(1, <g>0</g>): id = <g>int</g> #(3, <g>2</g>): info_type_id]
  -> <g>Table</g> "info_type" (index=1)
   -> <g>Scan Filter</g> [<g>VARCHAR</g> #(1, <g>1</g>): info = <y>'top 250 rank'</y>]
  -> <g>Table</g> "movie_info_idx" (index=3)\end{lstlisting} 
  \caption{First sub-IR from 1a.} 
  \label{fig:1a-sub-ir} 
 \end{subfigure} 

 \begin{subfigure}[t]{0.48\columnwidth} 
  \centering 
  \begin{lstlisting}[style=sqlstyle] 
-- Second Sub-SQL from Query 1b:
SELECT movie_info_idx.movie_id
FROM movie_info_idx, 
        info_type
WHERE info_type.info = 
        'bottom 10 rank' 
 AND info_type.id = 
        movie_info_idx.info_type_id;
\end{lstlisting} 
  \caption{Second sub-SQL from 1b.} 
  \label{fig:1b-sub-sql} 
 \end{subfigure} 
 \hfill 
 \begin{subfigure}[t]{0.48\columnwidth} 
  \centering 
  \begin{lstlisting}[style=cppstyle] 
// Second Sub-IR from Query 1b:
<g>Projection</g> [<g>int</g> #(3, <g>1</g>): movie_id]
 -> <g>Inner Join</g> [<g>int</g> #(1, <g>0</g>): id = <g>int</g> #(3, <g>2</g>): info_type_id]
  -> <g>Table</g> "info_type" (index=1)
   -> <g>Scan Filter</g> [<g>VARCHAR</g> #(1, <g>1</g>): info = <y>'bottom 10 rank'</y>]
  -> <g>Table</g> "movie_info_idx" (index=3)\end{lstlisting} 
  \caption{Second sub-IR from 1b.} 
  \label{fig:1b-sub-ir} 
 \end{subfigure} 

 \begin{subfigure}[t]{0.48\columnwidth} 
  \centering
  \begin{lstlisting}[style=sqlstyle] 
-- Third Sub-SQL from Query 17a: 
SELECT movie_companies.movie_id
FROM movie_companies, 
         company_name
WHERE company_name.country_code = 
        '[us]' 
 AND company_name.id = 
        movie_companies.company_id;
\end{lstlisting} 
  \caption{Third sub-SQL from 17a.} 
  \label{fig:17a-sub-sql} 
 \end{subfigure} 
 \hfill 
 \begin{subfigure}[t]{0.48\columnwidth} 
  \centering 
  \begin{lstlisting}[style=cppstyle] 
// Third sub-IR from Query 17a: 
<g>Projection</g> [<g>int</g> #(3, <g>1</g>): movie_id]
 -> <g>Inner Join</g> [<g>int</g> #(1, <g>0</g>): id = <g>int</g> #(3, <g>2</g>): company_id]
  -> <g>Table</g> "company_name" (index=1)
   -> <g>Scan Filter</g> [<g>VARCHAR</g> #(1, <g>1</g>): country_code = '[us]']
  -> <g>Table</g> "movie_companies" (index=3)\end{lstlisting} 
  \caption{Third sub-IR from 17a.} 
  \label{fig:17a-sub-ir} 
 \end{subfigure}

\caption{Sub-query examples from JOB for different cache hitting scenarios. The blue highlights in Figure~\ref{fig:1a-sub-ir} and Figure~\ref{fig:1b-sub-ir} indicate that the only difference between these two sub-IRs is the constant literal that the parametric caching can hit. The green highlights in all three sub-IRs display the pattern that template caching checks. We show the IR in a readable tree format.} 
\label{fig:cache-examples} 
\end{figure}

\subsection{Multi-tier Caching}\label{compilation-amortize:cache}

\tool{} provides different caching tiers within the same run, including \texttt{strict caching}, \texttt{parametric caching}, and \texttt{template caching}. Thanks to its sub-query compilation mechanism, \tool{} can cache sub-queries across different queries during runtime. Compared to caching the entire query, sub-queries from different queries often provide greater opportunities to yield identical or similar execution plans, enabling more efficient caching. Because the runtime variables and conditional branches introduced in Section~\ref{section:adaptive-compilation} are emitted in the IR and machine code, \tool{} needs to verify them using the caching strategies to ensure correctness.

\smartpara{Strict Caching}
This caching strategy requires an identical IR, including table names, column indices, and literal constant values. When an identical IR appears again within the same run, \tool{}'s \texttt{strict caching} can reuse the compiled object file. However, \texttt{strict caching} misses when table names or column indices differ. For example, in Figure~\ref{fig:cache-examples}, queries \texttt{1a}, \texttt{1b}, and \texttt{17a} have no identical IR, so \texttt{strict caching} always misses for these queries.

\smartpara{Parametric Caching}
This caching strategy captures the same table and column identities, and the same plan structure, but constant values can be different. \tool{} sets a placeholder with type tags for the constant values and passes the actual value via a parameter buffer at runtime rather than compiling it in at compile time. The constant literal usually appears in the filter nodes. Figure~\ref{fig:cache-examples} shows an example. The only difference between the sub-query of \texttt{1a} (cf. Figure~\ref{fig:1a-sub-sql}) and the sub-query of \texttt{1b} (cf. Figure~\ref{fig:1b-sub-sql}) is the constant literal of ``\texttt{info\_type.info}''. Comparing their IR in Figure~\ref{fig:1a-sub-ir} and Figure~\ref{fig:1b-sub-ir}, they share the same tables and columns; the only difference is the constant value of the \texttt{Scan Filter}, as shown in the blue highlights. Note that the \texttt{Scan Filter}'s type and index should match ``\texttt{VARCHAR \#(1, 1)}'' in this example. When this condition is met, \tool{}'s \texttt{parametric caching} can compile an object file where the constant value is a variable buffer. Its actual value will be set when the real sub-query is executed during runtime.

\smartpara{Template Caching}
To improve the cache hit rate, \tool{} provides \texttt{template caching} that abstracts away table and column identity. Columns become positional indices, shown as $c_i$. Table names and indices are replaced with placeholders, and the actual table and column representation is shown as ``$type~\#(\_, c_i): \_$''. Different node types have their own symbols, e.g., $P$ for projections, $J$ for joins, $F$ for filters, etc. For each sub-query, \tool{} first constructs its template model by serializing the IR. Then it looks up the serialized template in the cache. In the example of Figure~\ref{fig:cache-examples}, sub-queries from \texttt{1a} (cf. Figure~\ref{fig:1a-sub-sql}), \texttt{1b} (cf. Figure~\ref{fig:1b-sub-sql}), and \texttt{17a} (cf. Figure~\ref{fig:17a-sub-sql}) scan from different tables, so \texttt{parametric caching} misses. However, \tool{} checks their IR patterns in Figure~\ref{fig:1a-sub-ir}, Figure~\ref{fig:1b-sub-ir}, and Figure~\ref{fig:17a-sub-ir} and finds they share the same query structure with identical column index and type (as the green highlights show), so \texttt{template caching} successfully hits.

\subsection{Pipelining Compilation with Execution}\label{compilation-amortize:intertwine}

\begin{figure}[!t]
    \centering
    \includegraphics[width=.8\linewidth]{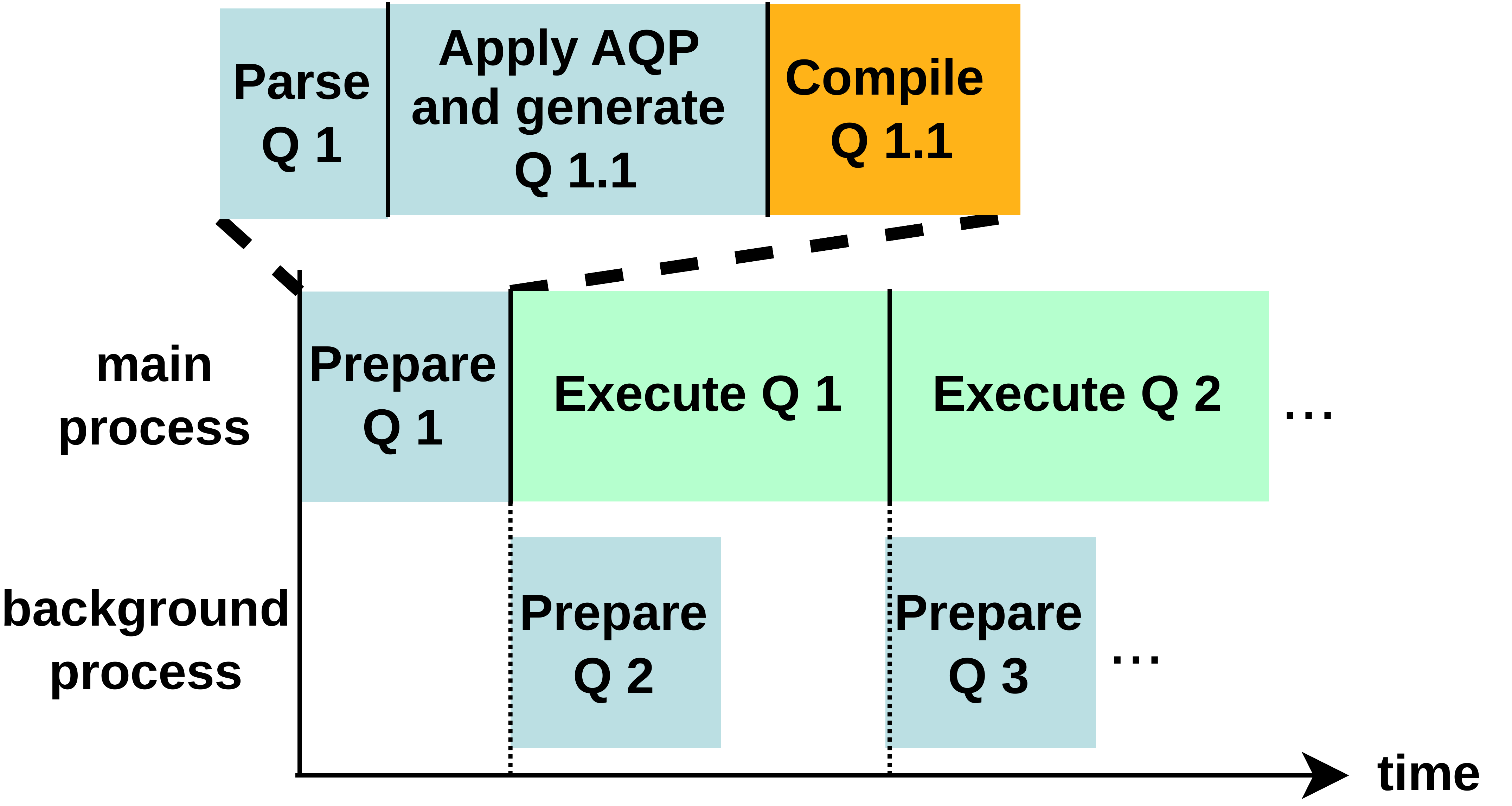}
    \caption{Lookahead preparation where the preparation of the next query (including the compilation of the first sub-query) can be hidden when executing the current query. We use the symbol ``Q \texttt{i}'' to represent the query \texttt{i}, and use the symbol ``Q \texttt{i.j}'' to represent the j$^{\text{th}}$ sub-query of query \texttt{i}.}
    \label{fig:look-ahead}
\end{figure}

\begin{figure}[!t]
    \centering
    \includegraphics[width=\linewidth]{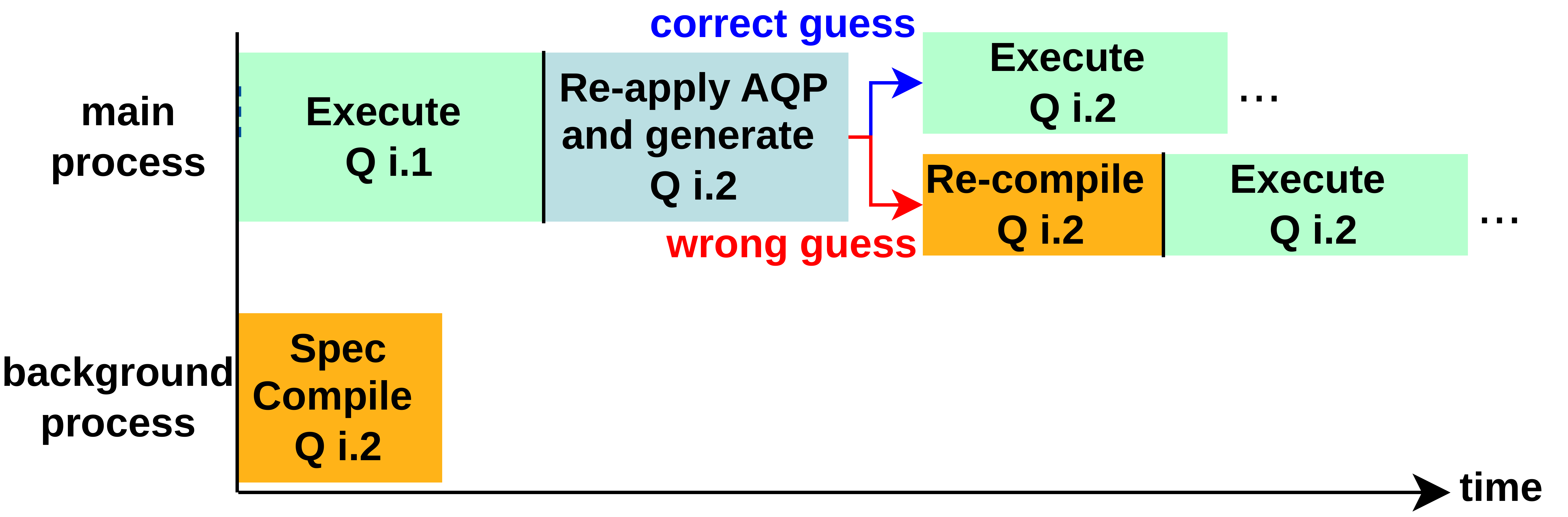}
    \caption{Speculative JIT compilation overlaps the compilation of sub-query \texttt{j+1} with the execution of sub-query \texttt{j} within the same query, thereby hiding compilation latency at the risk of incorrect speculation. We use the symbol ``Q \texttt{i.j}'' to represent the j$^{\text{th}}$ sub-query of query \texttt{i}.}
    \label{fig:speculative-jit}
\end{figure}

To amortize the compilation time of JIT, \tool{} intertwines the compilation and execution by pipelining. \tool{} achieves this idea at both the query level and the sub-query level. For the query-level pipelining, called \texttt{lookahead preparation}, it hides the first sub-query's compilation time and a portion of each query's preparation time (i.e., parsing the query, applying the AQP strategies, calling the external DBMS's optimizer, etc.) while executing the previous query, as shown in Figure~\ref{fig:look-ahead}. For sub-query-level pipelining, called \texttt{speculative JIT}, it hides the compilation time of each sub-query (except the first one, which is handled by \texttt{lookahead preparation}) while executing the previous sub-query, as shown in Figure~\ref{fig:speculative-jit}.

\smartpara{Lookahead Preparation}
The \texttt{lookahead preparation} is inspired by the fact that every single query is independent of the others. In a machine with multi-cores that can run multiple threads, this idea gives the chance to split out one background thread for pre-compiling the next query, while the remaining threads execute the current query. This assumes the next query is already known, as in batch or scheduled workloads.
Pipelining compilation and execution could be difficult for classical query compilers, which have to spend a long time compiling the whole query. 
A common scenario arises when single-threaded compilation of the next query takes longer than multi-core execution of the current query, making the pipelining approach slower and unpredictable.
In this case, the end-to-end time of query-level \texttt{lookahead preparation} is likely to be slower than sequential compilation and execution with all physical cores. 

Thanks to the mechanism of AQP, it takes much less time to compile a sub-query than to compile the whole query. \tool{} takes one background thread to pre-compile the first part of the next query and also prepare the setup, including parsing the next query and applying the AQP strategy to generate sub-queries\footnote{Strictly speaking, query preparation includes more than the first sub-query's compilation. However, \texttt{lookahead preparation} follows the same pipelining idea as \texttt{speculative JIT}, so we discuss it in this section.}, while it is executing the current query, as shown in Figure~\ref{fig:look-ahead}. In this diagram, \tool{} hides the preparation time of the second/third query while executing the first/second query.
Because the first sub-query's preparation only depends on the AQP strategy, there is no risk of incorrect sub-query generation and compilation, unless the AQP strategy is changed dynamically during runtime.

\smartpara{Speculative JIT}
For the sub-query level pipelining, \texttt{speculative JIT} hides the compilation latency between different sub-queries with a risk of wrong guesses. Figure~\ref{fig:speculative-jit} shows the timeline of this process. \tool{} speculatively compiles the subsequent sub-query (\texttt{sub-IR j+1}) while executing the current sub-query (\texttt{sub-IR j}) to hide the compilation time.
However, two consecutive sub-queries may have data dependencies, meaning the actual \texttt{sub-IR j+1} cannot be decided without intermediate results from \texttt{sub-IR j}.
As a result, speculative compilation of the subsequent sub-query may become invalid (due to changed intermediate cardinalities and the query plan), necessitating recompilation, as shown by the red ``wrong guess'' arrow in Figure~\ref{fig:speculative-jit}. At this point, we have to recompile this sub-query (\texttt{sub-IR j+1}).





%% file: portable_gradual_query_compiler.tex
\begin{figure}[!t]
    \centering
    \includegraphics[width=.7\linewidth]{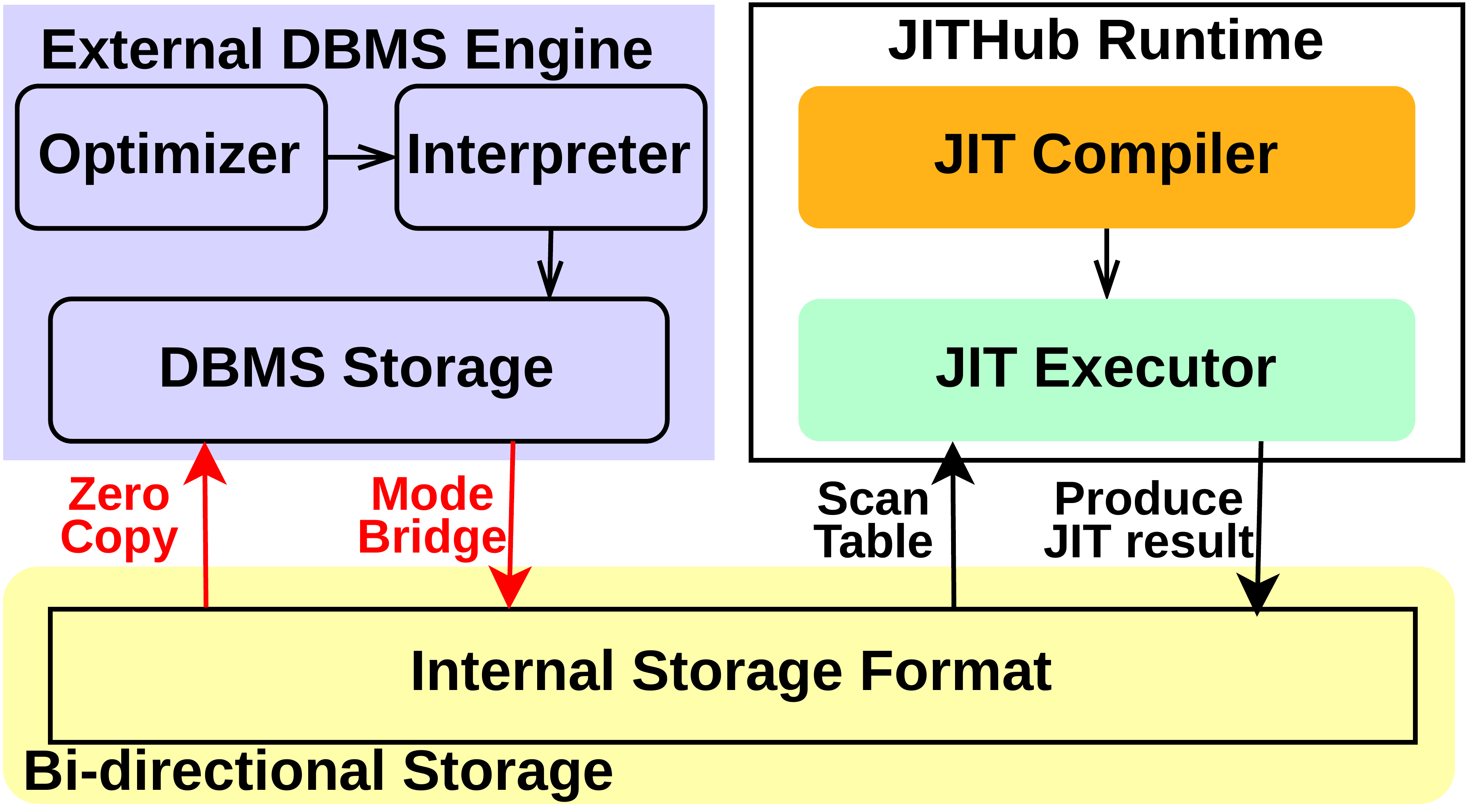}
    \caption{Bi-directional storage provides data and receives results for \tool{}'s compilation and execution, and converts intermediate results from internal storage format to external DBMS format, which is used by the external DBMS engine. Zero copy sends the intermediate result from \tool{} to the external DBMS without materialization.
    When a sub-query incurs an error with JIT and has to fall back to the DBMS's interpretation path, mode bridge brings the interpreted result back to \tool{} to continue the subsequent sub-query's analysis and compilation.}
    \label{fig:storage-arch}
\end{figure}

\section{Query Compiler Portability}\label{section:portable-compiler}

In this section, we describe how \tool{} can be portable and reusable across different DBMS engines. Most modules are shared and engine-agnostic in \tool{}, including the \texttt{Parser}, \texttt{AQP Module}, \texttt{Multi-tier Caching}, \texttt{JIT Compiler}, and \texttt{JIT Executor}, as shown in Figure~\ref{fig:arch}. However, when a new DBMS engine comes, \tool{} needs to handle data interaction with the new engine, which requires \texttt{bi-directional storage}, as described in Section~\ref{portable-compiler:storage}. Besides, \tool{} reuses the DBMS engine's optimizer, especially the join order optimization, for a better plan, so the \texttt{Engine Adapter} needs to be extended for the new DBMS, as described in Section~\ref{portable-compiler:engine-adapter}.

\subsection{Bi-directional Storage}\label{portable-compiler:storage}

\tool{} provides a bi-directional storage layer to communicate between \tool{}'s JIT runtime and external DBMS engines, as shown in Figure~\ref{fig:storage-arch}. As the data channel between the \tool{} runtime and the external DBMS, it retrieves and stores base tables and intermediate results. When a sub-query is JIT-compiled, it requires data from base tables and temporary tables (intermediate results) from the \texttt{Bi-directional Storage Module} for execution, then stores the intermediate result (as a temporary table) in the internal columnar storage. At the same time, it transmits intermediate results to and from the external DBMS. We propose two optimizations, \texttt{zero copy} and \texttt{mode bridge}, to optimize this process.
Both optimizations are engine-specific, as shown in Figure~\ref{fig:storage_api}. Supporting a new DBMS engine in \tool{} requires extending \texttt{zero copy} to the engine's temporary table storage and \texttt{mode bridge} to the engine's data types.

\begin{figure}[t]
\centering
\begin{subfigure}[t]{\columnwidth}
\begin{lstlisting}[language=C++]
class BidirecStorage {
public:
 virtual void ZeroCopy(const std::string &temp_table_name, const EngineAdapter &adapter) = 0;
 virtual BidirecStorage* ModeBridge(const std::string &temp_table_name, const Type &type, const EngineAdapter &adapter) = 0;
};
\end{lstlisting}
\caption{APIs for zero copy and mode bridge optimizations.}\label{fig:storage_api}
  \end{subfigure}

  \centering
\begin{subfigure}[t]{\columnwidth}
\begin{lstlisting}[language=C++]
class EngineAdapter {
public:
 virtual Plan* ExtractPlan(const std::string &sub_sql) = 0;
 virtual void UpdateCard(const std::string &temp_table_name, int64_t card) = 0;
};
\end{lstlisting}
  \caption{APIs for extending new DBMS engines.}\label{fig:db_adapter_api}
  \end{subfigure}
  \caption{\tool{} API foundations.}\label{fig:aqphub_api}
\end{figure}

\smartpara{Zero Copy}
To reuse the external DBMS's optimizer (as shown in Figure~\ref{fig:arch}), \tool{} sends intermediate results to the external DBMS's storage by SQL statements of \texttt{CREATE TEMP TABLE} and \texttt{INSERT}.
However, if the external DBMS is open-source and integrated with \tool{}, the materialization overhead can be avoided by the \texttt{zero copy} optimization. For in-memory DBMSs, like DuckDB, \texttt{zero copy} can redirect the pointer of intermediate results from \tool{}'s JIT runtime to the external DBMS's temporary table, eliminating the overhead of materialization in the DBMS. 
For on-disk DBMSs, like PostgreSQL, \texttt{zero copy} can read intermediate results from the Linux shared-memory filesystem (\texttt{tmpfs})~\cite{linux_tmpfs, snyder1990tmpfs} directly instead of its on-disk storage. \tool{} hooks into PostgreSQL's planner to inject a custom scan function, bypassing the \texttt{COPY} process for the temporary tables and the buffer pool (PostgreSQL's \texttt{shared\_buffers})~\cite{postgresql_shared_buffers, effelsberg1984principles}. 
Both of them require the name of the temporary table and the specific engine's object, as shown in Figure~\ref{fig:storage_api}.

\smartpara{Mode Bridge}
This works when a compilation error occurs in a sub-query. When a sub-query cannot be supported by JIT compilation, \tool{} falls back to the external engine's execution path. Because subsequent sub-queries typically require the intermediate results of the preceding sub-query during either compiled or interpreted execution, when a fallback happens, \tool{} employs \texttt{mode bridge}, as shown in Figure~\ref{fig:storage_api}, to bring the interpreted intermediate result back to its internal storage. Specifically, \tool{} implements this by first allocating an internal storage buffer with the mapped data types, then materializing it via row-by-row memory copy.
This mechanism enables the continuous compilation and execution of subsequent sub-queries on the JIT side. Otherwise, all subsequent sub-queries would be forced to undergo interpreted execution within the external DBMS.

\subsection{Engine Adapter}\label{portable-compiler:engine-adapter}

As described in Section~\ref{section:design}, \tool{} reuses the plan-level optimization from the external DBMS engine to obtain the optimized physical plan. Then \tool{} generates the internal IR by preserving the build/probe side, join type, plan shape, etc. To support a new DBMS engine in \tool{}, we extend the \texttt{Engine Adapter Module} to support the new engine's plan extraction and cardinality update interfaces, as shown in Figure~\ref{fig:db_adapter_api}. For portability and generality, \tool{} uses standard SQL as an interface and implements it by calling the DBMS engine's API. This enables support for closed-source DBMS engines within \tool{} as well (except the \texttt{zero copy} optimization), as long as they support standard SQL.


%% file: evaluation.tex
\section{Experimental Evaluation}\label{section:eval}

In this section, we evaluate the performance of \tool{} by measuring query execution and compilation times on JOB and on DSB at a scale factor of $50$. First, we introduce our experimental setup in Section~\ref{eval:setup}. 
Then, we evaluate the overall performance in Section~\ref{eval:overall} and the performance effect of each module in detail with ablation studies from Section~\ref{eval:code-design} to Section~\ref{eval:storage}.
The following research questions (RQs) drive the evaluation: 
\begin{itemize}
    \item RQ1: How much does \tool{} narrow the gap between DuckDB/PostgreSQL and the SOTA (Section~\ref{eval:overall})?
    \item RQ2: How much does each component (AQP and JIT) contribute to the performance
    (Section~\ref{eval:code-design})? 
    \item RQ3: 
    How much do runtime statistics contribute to JIT in \tool{} (Section~\ref{eval:runtime-stat})?
    \item RQ4: How much do different choices of compiler backend, caching strategies, and pipelining contribute to reducing the compilation latency (Section~\ref{eval:compile-time})?
    \item RQ5: How does \tool{}'s bi-directional storage affect performance (Section~\ref{eval:storage})?
\end{itemize}

\subsection{Experimental Setup}\label{eval:setup}
In this section, we describe the general setup of the evaluation, including the prototype, testbed, workloads, and the metrics.

\smartpara{Prototype}
We integrate \tool{} with two widely used DBMS engines, DuckDB with version $1.5.2$ and PostgreSQL with version $18.3$. We use their default settings for both DBMSs. PostgreSQL's JIT is enabled by default. We compare Umbra via Docker with the latest version $26.10$~\cite{Umbra}.

\smartpara{Integration Effort}
We integrate \tool{} with DuckDB by adding around $2,400$ LoC and PostgreSQL by around $1,400$ LoC.

\smartpara{Hardware} 
We conducted all experiments on an \texttt{x86\_64} Dell server with a single Intel(R) Xeon(R) E-2236 CPU (12 threads) at 3.40 GHz, 64 GB DDR4 RAM at 2666 MHz, 1 $\times$ 931.5 GB SATA HDD (6 Gb/s).

\smartpara{Measurement Tools and Method} 
For the end-to-end time, we use the hyperfine tool \cite{hyperfine_tool} with 5 times of warmup, and we report the average of 10 runs. 
For the performance breakdown, we use the high-resolution clock timer function in C++ \cite{high_resolution_clock}. We collect the statistics by running `\texttt{ANALYZE;}' before measuring the performance. Our measurements exclude the base table loading time.

\smartpara{Workloads}
We use two workloads for our evaluation: (1) the JOB (from $3$ joins to $16$ joins) with the IMDB dataset~\cite{job_benchmark} (relations from $4$ rows to $36,244,344$ rows) and (2) the DSB~\cite{dsb_benchmark} (from $1$ join to $10$ joins) with a scale factor of 50. \tool{} supports all $113$ queries from JOB, and supports all $30$ queries from the Select-Project-Join (SPJ) and aggregation categories of DSB.\footnote{\tool{} does not support multi-block queries due to the limitation of \AQPHub{}.}
In the ablation studies, we found the same takeaway message for \tool{} (DuckDB) and \tool{} (PostgreSQL) across JOB and DSB benchmarks. So we only report the performance numbers and analyses for \tool{} (DuckDB) on JOB, unless stated otherwise. 
We did not measure the TPC-H benchmark~\cite{tpch} because only four queries have more than five joins. Thus, most queries cannot benefit from \tool{} with AQP.

\smartpara{Evaluation Metrics}
We verify correctness and evaluate end-to-end running time as our main metrics. For correctness verification, we generate the golden data from the vanilla version and compare the results of each query with those produced by \tool{}. For running time, we evaluate the sum of each benchmark. 

\begin{table}[t]
\caption{\tool{} speeds up PostgreSQL by $3.05\times$ on JOB and $1.65\times$ on DSB, and DuckDB by $2.05\times$ on JOB and $1.08\times$ on DSB. This table shows the total end-to-end time in \textit{seconds}.}\label{tab:q1_sum}
\resizebox{\columnwidth}{!}{
\begin{tabular}{llllll}
\hline\hline
        & \begin{tabular}[c]{@{}l@{}}Vanilla\\ PostgreSQL\end{tabular} &
  \begin{tabular}[c]{@{}l@{}}\tool{} \\ (PostgreSQL)\end{tabular} &
  \begin{tabular}[c]{@{}l@{}}Vanilla\\ DuckDB\end{tabular} &
  \begin{tabular}[c]{@{}l@{}}\tool{}\\ (DuckDB)\end{tabular} & Umbra \\ \hline
JOB     & 140.40              & 45.96               & 9.44           & 4.61            & 3.31  \\ \hline
DSB\_50 & 160.59             & 97.16               & 2.00           & 1.85            & 1.16  \\ \hline\hline
\end{tabular}
}
\end{table}

\begin{figure}[!t]
    \centering
    \includegraphics[width=\linewidth]{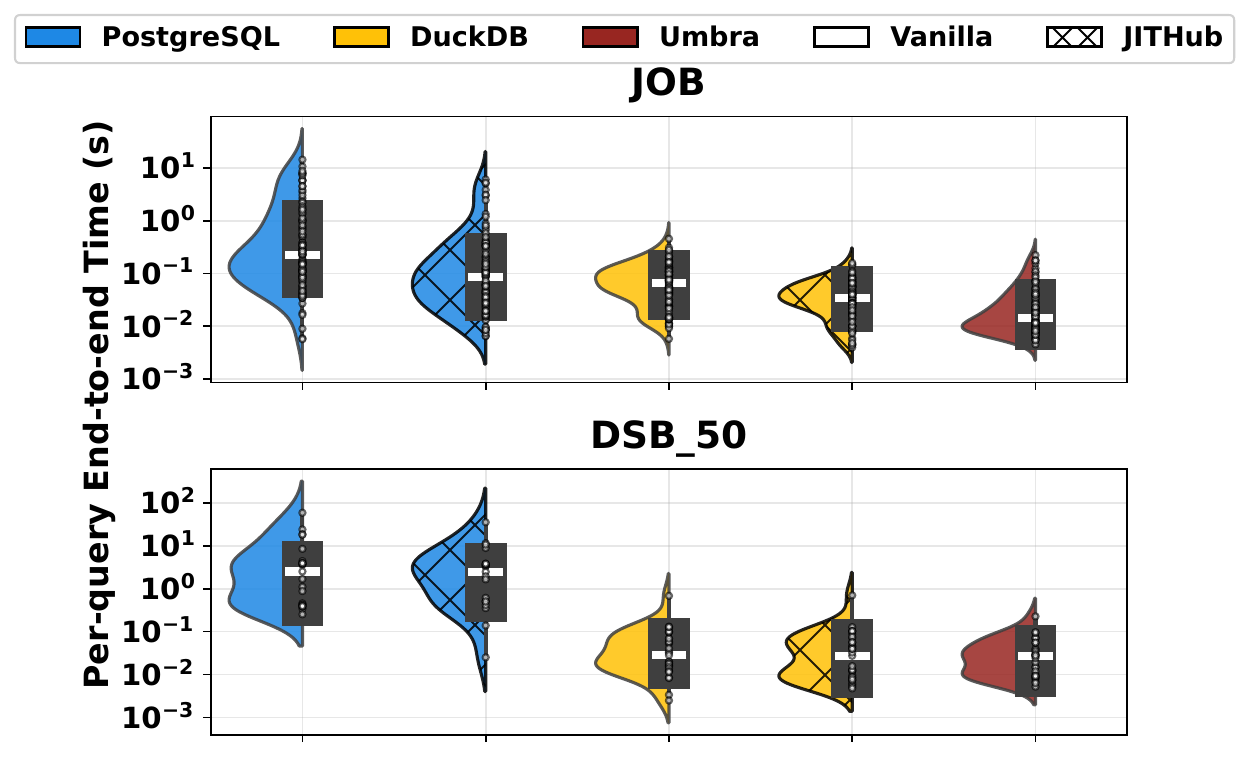}
    \caption{RQ1: Performance of vanilla DuckDB/PostgreSQL, their \tool{} integration, and Umbra.}
    \label{fig:q1}
\end{figure}

\subsection{RQ1: Overall Evaluation}\label{eval:overall}
In this section, we aim to answer \textbf{RQ1} and gain an intuitive understanding of the overall performance impact of \tool{}. We measure vanilla DuckDB and PostgreSQL as the baseline, and \tool{} integration for each engine as the variants. Then we compare them with the SOTA DBMS, Umbra~\cite{neumann2020umbra, kersten2021tidy}.

\smartpara{Overall}
Table~\ref{tab:q1_sum} shows the total end-to-end performance comparison, indicating that \tool{} helps both PostgreSQL and DuckDB more on JOB than on DSB. In particular, \tool{} improves DuckDB by only $8\%$ on the DSB benchmark because of the small number of sub-queries, as we discuss below. Compared to Umbra, \tool{} narrows the performance gap for both PostgreSQL and DuckDB across two benchmarks.

\smartpara{Drilldown}
Figure~\ref{fig:q1} shows per-query end-to-end time comparison using violin plots to compare vanilla and \tool{} for PostgreSQL (in blue) and for DuckDB (in yellow). Then we compare them with Umbra (in brown).
We observe that \tool{} improves the median and interquartile range for both PostgreSQL and DuckDB on JOB. For DSB, \tool{} speeds up outliers for PostgreSQL, which is the reason for the $1.65\times$ in Table~\ref{tab:q1_sum}. 
The performance difference between vanilla DuckDB, \tool{} (DuckDB), and Umbra on DSB is marginal.

\begin{table}[t]
\caption{This table shows the number of queries and joins, and the number of sub-queries generated by the \AQPHub{}'s split strategy for each benchmark.}\label{tab:join_sub_queries_num}
\resizebox{.74\columnwidth}{!}{
\begin{tabular}{llll}
\hline\hline
    & Queries & Total Joins & Total Sub-queries \\ \hline
JOB & 113     & 864         & 562               \\ \hline
DSB\_50 & 30      & 108         & 54                \\ \hline\hline
\end{tabular}
}
\vspace{-0.2cm}
\end{table}

To understand the different effects of \tool{} on JOB and DSB, Table~\ref{tab:join_sub_queries_num} reports the total number of joins and the number of sub-queries generated from \AQPHub{}'s split strategy. 
For JOB, each query involves an average of around $8$ joins and is decomposed into an average of $5$ sub-queries. 
\tool{} generates up to $12$ sub-queries with \texttt{29a} and \texttt{29b}, providing plenty of fresh runtime statistics for optimization.
In contrast, each query in the DSB benchmark involves an average of around $4$ joins and is decomposed into an average of $2$ sub-queries. 
Only two queries ($084$ and $091$) can be split into a maximum of $5$ sub-queries. The small number of sub-queries fails to provide sufficient runtime information to optimize.

\smartpara{Conclusion}
Our analysis reveals that \tool{} benefits more for join-heavy workloads, like JOB.
With more joins, the AQP split strategy can split out more sub-queries. With more sub-queries, \tool{} has a higher chance of collecting more runtime statistics from the execution of sub-queries for better JIT optimization and a higher chance of caching and pipelining.
On the other hand, this reveals that one limitation of \tool{} is the AQP split strategy. For AQP methods that decompose into more sub-queries, \tool{} has more opportunities for optimization.

\begin{figure}[!t]
    \centering
    \includegraphics[width=.63\linewidth]{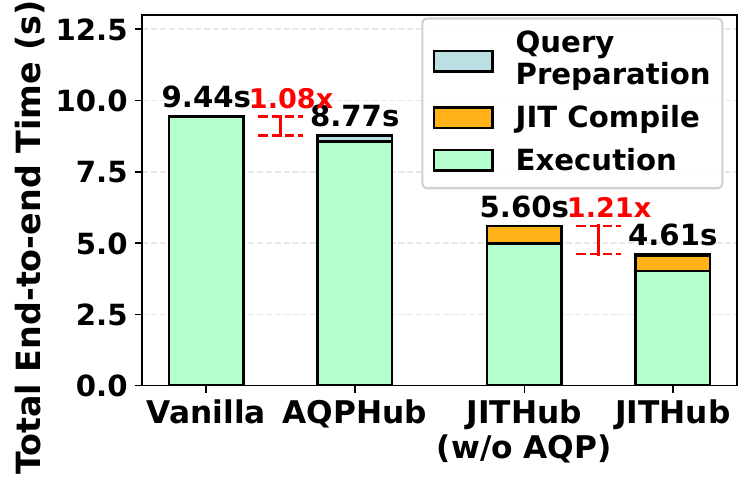}
    \caption{RQ2: Performance effect of AQP and JIT separately on the JOB with \tool{}~(DuckDB).}
    \label{fig:q2}
\end{figure}

\subsection{RQ2: Performance Effect of AQP/JIT Co-design}\label{eval:code-design}

In this section, we aim to answer \textbf{RQ2} by analyzing the performance effect of the AQP split strategy and the JIT compilation separately, and evaluating the influence of combining AQP and JIT together. Based on the observation in Section~\ref{eval:overall}, we learn that AQP's split strategy has an effect on \tool{}'s performance. However, it remains unclear whether the performance improvement comes from the AQP strategy alone. To answer this question, we compare performance with different settings between vanilla, \AQPHub{}, \tool{} (without AQP), and \tool{} with DuckDB on JOB, as shown in Figure~\ref{fig:q2}. We observe the same takeaway from DuckDB and PostgreSQL on both JOB and DSB, so we only report one here.

\smartpara{Overall}
Figure~\ref{fig:q2} shows the total end-to-end time comparison with a performance breakdown, including the execution time, the JIT compilation time (when JIT is enabled), and the query preparation time (especially the AQP's process time, if the AQP is enabled). Based on Figure~\ref{fig:q2}, we make the following observations. First, both \AQPHub{} (without JIT) and JIT of \tool{} (without AQP) improve performance compared to vanilla, but JIT improves more. Second, with the AQP strategy, \tool{} further improves the end-to-end performance compared to \tool{} (without AQP) by $1.21\times$. Third, comparing the first pair of bars with the second pair, AQP brings a larger speedup by refining runtime statistics for JIT-compiled execution than DuckDB's vectorized interpretation, as the red dashed lines show in Figure~\ref{fig:q2}.

\smartpara{Drilldown}
We now explain these three observations.
The performance improvement of \AQPHub{} compared to vanilla comes from the AQP strategies. The speedup of \tool{} (without AQP) comes from all JIT optimizations where statistics are collected from base tables and propagated by the external DBMS~\cite{duckdb110, duckdb-jfp-pr}.
However, \tool{} gains a better improvement than either AQP or JIT (without AQP) alone by collecting fresh runtime statistics by executing each sub-query and employing the optimizations with updated statistics of intermediate results. We will analyze the performance effect of runtime statistics in \textbf{RQ3} (Section~\ref{eval:runtime-stat}).

On the other hand, \AQPHub{} has a visible query preparation time, which is negligible in \tool{} (the fourth bar in Figure~\ref{fig:q2}). The compilation time difference between the \tool{} (without AQP) and \tool{} is negligible. We will address these in \textbf{RQ4} (Section~\ref{eval:compile-time}).

\smartpara{Conclusion}
Figure~\ref{fig:q2} shows that \tool{} gains a better end-to-end performance improvement than \AQPHub{} and \tool{} (without AQP). In fact, by co-designing AQP and JIT, \tool{} gains more speedup from AQP and JIT techniques compared to either of them alone. This reveals that AQP and JIT mutually reinforce each other, rather than merely being complementary.

\begin{figure}[t]
    \centering
    \includegraphics[width=\linewidth]{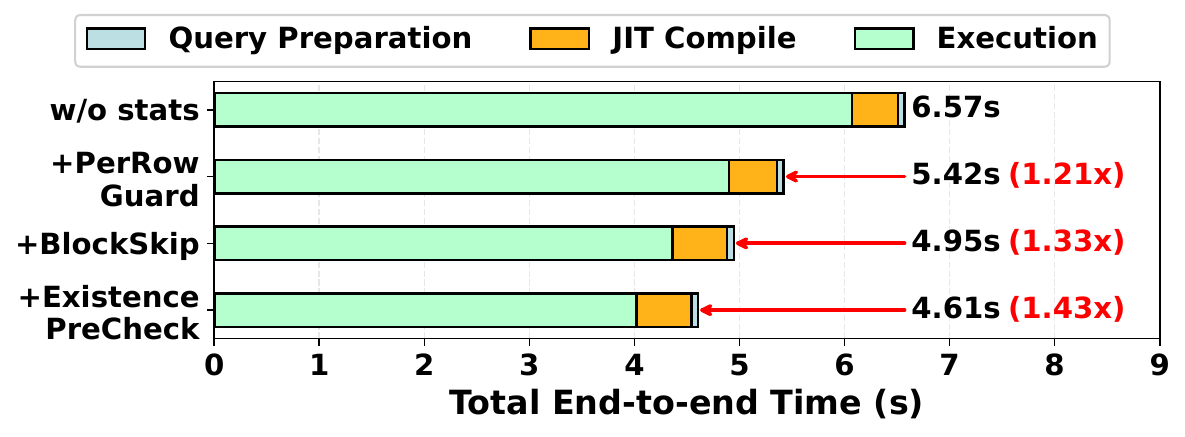}
    \caption{RQ3: Performance effect of runtime statistics on \tool~(DuckDB) on JOB. The topmost bar is the baseline (with no updated runtime statistics). Each subsequent bar adds one optimization with updated statistics.}
    \label{fig:q3}
\end{figure}

\subsection{RQ3: Performance Effect of Runtime Statistics}\label{eval:runtime-stat}

In this section, we aim to answer \textbf{RQ3} by analyzing the performance effect of the runtime-statistics-enabled optimization. We observe a speedup in \tool{}, with statistics updated by AQP, compared to \tool{} (without AQP) in Section~\ref{eval:code-design}. However, the reason is not yet clear. To address this, we have a performance breakdown by having \tool{} without updated statistics as the baseline and comparing each runtime-statistics-enabled optimization, including \texttt{per-row guard}, \texttt{block skip}, and \texttt{existence pre-check}, as variants, as shown in Figure~\ref{fig:q3}. 
We show the performance breakdown only with \tool{} (DuckDB) on JOB because we saw a similar takeaway across the other settings.

\smartpara{Overall: end-to-end}
Figure~\ref{fig:q3} shows the performance breakdown from the baseline of not updating statistics (the topmost) by gradually adding one more optimization that is enabled by runtime statistics. Performance improves incrementally as each optimization is applied. With all optimizations driven by runtime statistics, \tool{} gains a $1.43\times$ end-to-end speedup compared to the baseline.

\smartpara{Overall: execution}
Then, we show how much execution improvement is gained by adaptive query compilation with updated runtime statistics in \tool{}.
With all optimizations enabled, \tool{} speeds up the execution time of \tool{} (DuckDB) by $1.51\times$.

\smartpara{Drilldown}
With a deeper analysis, we have the following observations. First, the execution portion is the vast majority of the bar in each configuration, indicating that the optimizations target the right bottleneck.
Second, each optimization contributes incrementally, but the \texttt{per-row guard} contributes the most. This reveals that the biggest speedup for optimization with updated runtime statistics comes from skipping rows where the foreign key lies outside the build-side key's range. Especially for queries with complex joins and heavy base tables, filtering out obviously non-matching rows based on runtime information in advance can reduce probe overhead.
On the other hand, the compilation time increases when adding \texttt{per-row guard} and \texttt{block skip} optimizations. However, the speedup in execution offsets the extra compilation overhead, resulting in an overall improvement in end-to-end performance.

Furthermore, we observe that \tool{} (without AQP) in Figure~\ref{fig:q2} is faster than \tool{} without updating runtime statistics. 
This is because the external DBMS successfully propagates base table statistics across the whole query~\cite{duckdb110, duckdb-jfp-pr}, but it stops at the sub-query boundaries with AQP, as mentioned in Section~\ref{adaptive-compilation:runtime-guided}.

\smartpara{Conclusion}
Our analysis reveals that the compilation optimization with updated runtime statistics in \tool{} improves the end-to-end time significantly, despite the extra overhead of the compilation.

\subsection{RQ4: Performance Effect of JIT Compiler Backends, Multi-tier Caches, and Pipelining}\label{eval:compile-time}

In this section, we aim to answer \textbf{RQ4} on how different choices affect the compilation latency. 
As we observe in Section~\ref{eval:code-design}, \tool{} reduces the query preparation time compared to AQP, but it is not the case for the compilation time compared to \tool{} (without AQP), as shown in Figure~\ref{fig:q2}. 
To explain this, we analyze three dimensions for reducing the compilation time in \tool{},
including different compiler backends (Section~\ref{eval:backend}), multi-tier caches (Section~\ref{eval:caches}), and the pipelining strategies (Section~\ref{eval:pipelining}).

\begin{figure}[!t]
    \centering
    \includegraphics[width=.6\linewidth]{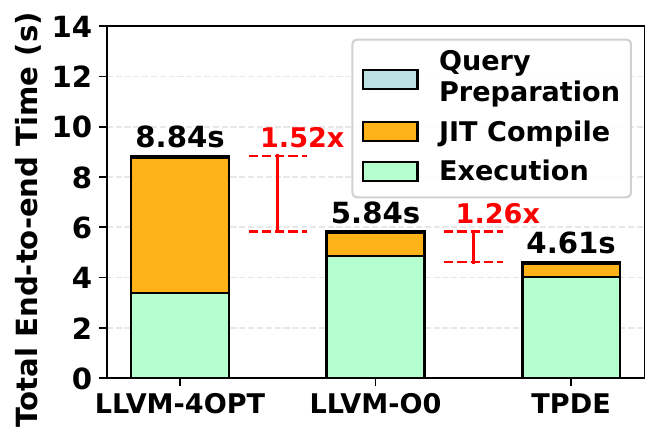}
    \caption{RQ4: Performance comparison between different JIT compiler backends in \tool{}~(DuckDB) on the JOB.}
    \label{fig:q4_1}
\end{figure}

\subsubsection{Performance Effect of JIT Compiler Backends}\label{eval:backend}
\tool{} provides three different compiler backends, including the \texttt{LLVM-4OPT}, \texttt{LLVM-O0}, and the \texttt{TPDE}. We compare performance between them with a performance breakdown to understand the execution time and compilation time with different compilers.

\smartpara{Overall}
Figure~\ref{fig:q4_1} shows the performance breakdown comparison between three different compilers. \texttt{TPDE} has the fastest end-to-end time, while the \texttt{LLVM-4OPT} is the slowest.

\smartpara{Drilldown}
Different compiler backends perform differently in terms of execution and compilation.
We observe that \texttt{LLVM-4OPT} has the fastest execution time compared to \texttt{LLVM-O0} and \texttt{TPDE}, indicating that it has the best optimization quality. However, the compilation time of \texttt{LLVM-4OPT} is even longer than its execution time, making it the slowest in end-to-end time. \texttt{LLVM-O0} spends less time in compilation than \texttt{LLVM-4OPT}, and results in a worse execution time. But its end-to-end time gains a $1.52\times$ speedup compared to \texttt{LLVM-4OPT}. \texttt{TPDE} achieves the fastest end-to-end time by having both the compilation and execution faster than \texttt{LLVM-O0}.

\smartpara{Conclusion}
It is interesting to observe that the fastest execution time does not mean the best end-to-end time in the JIT scenario. Even though \texttt{LLVM-4OPT} achieves the best compilation optimization quality, its excessively long compilation time results in an increase in the overall end-to-end time. On the other hand, \texttt{TPDE} gains a balance between optimization quality and compilation latency, and achieves the fastest end-to-end time. \tool{} gives an option to choose the compiler backend, enabling users to explore the effectiveness of different compiler backends for various DBMSs. In the experiments of this paper, we report the performance numbers with the default compiler backend, \texttt{TPDE}.

\begin{figure}[!t]
    \centering
    \includegraphics[width=\linewidth]{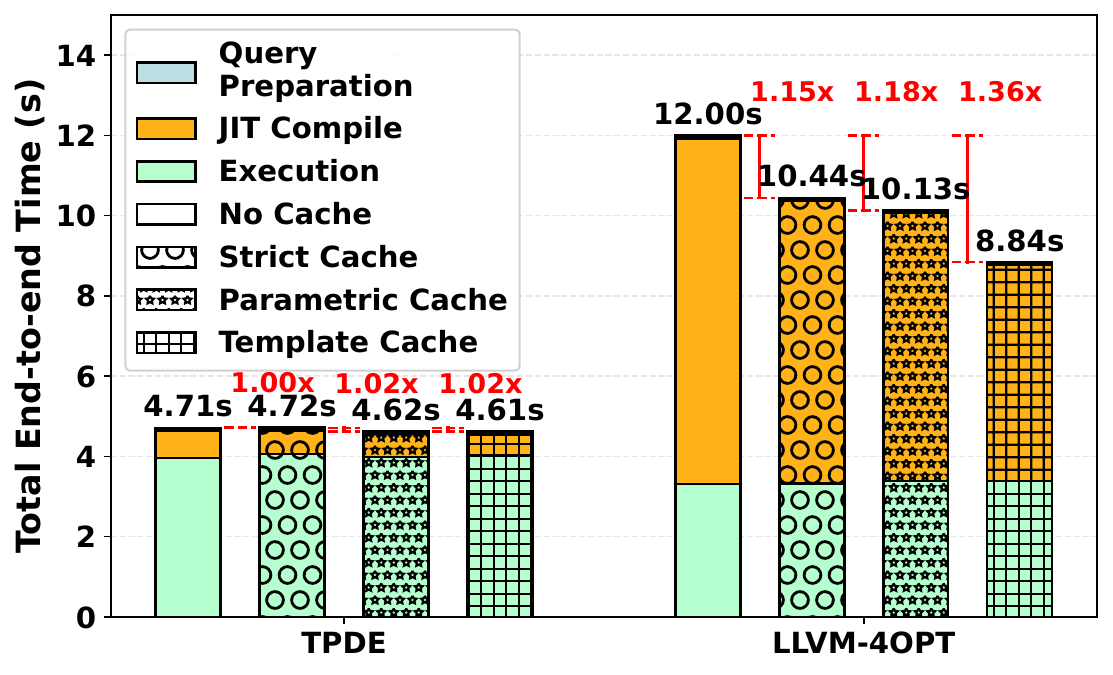}
    \caption{RQ4: Performance of different caching strategies in \tool{}~(DuckDB) on JOB.}
    \label{fig:q4_2}
\end{figure}

\subsubsection{Performance Effect of Multi-tier Caches}\label{eval:caches}
\tool{} introduces three levels of caching strategies, including \texttt{strict cache}, \texttt{parametric cache}, and \texttt{template cache}. To evaluate their performance effects, we compare performance breakdowns between different caching strategies in the \texttt{LLVM-4OPT}, \texttt{LLVM-O0}, and \texttt{TPDE} compiler backends.
We notice that the caching strategy comparisons show the same takeaway with \texttt{TPDE} and \texttt{LLVM-O0}, which is very different from \texttt{LLVM-4OPT}. So we only report the results with \texttt{LLVM-4OPT} and \texttt{TPDE}.

\smartpara{Overall: end-to-end}
Figure~\ref{fig:q4_2} shows the performance breakdown for different caching strategies with \texttt{TPDE} and \texttt{LLVM-4OPT} backends. Caching strategies improve \texttt{TPDE} marginally. However, for the \texttt{LLVM-4OPT} backend, the \texttt{template cache} achieves a $1.36\times$ end-to-end speedup compared to no caching strategy, and gains a better improvement than \texttt{strict cache} and \texttt{parametric cache}.

\smartpara{Overall: compilation}
By breaking it down, we show the compilation reduction using multi-tier caches.
By applying multi-tier cache strategies, \tool{} reduces the compilation time of \texttt{LLVM-4OPT} by $1.59\times$, \texttt{LLVM-O0} by $1.44\times$, and \texttt{TPDE} by $1.29\times$.

\smartpara{Drilldown}
Caching strategies aim to reduce the compilation time by reusing the compiled object when a similar IR pattern appears again. However, the process of checking caching hit/miss takes extra execution time. 
We observe that the \texttt{strict cache} reduces the compilation time with \texttt{TPDE} slightly, but increases the execution time. The reduction in compilation time it yields does not offset the increase in execution, making the end-to-end time unchanged. Even for the best caching strategy, \texttt{template cache}, it only brings a $1.02\times$ end-to-end speedup to \texttt{TPDE}.
On the other hand, all caching strategies help \texttt{LLVM-4OPT} to varying degrees. This is because compilation time is the main bottleneck of \texttt{LLVM-4OPT}, making it easier for \texttt{LLVM-4OPT} to benefit from caching strategies than \texttt{TPDE}. Even so, the end-to-end time of \texttt{LLVM-4OPT} with \texttt{template cache} is still larger than that of \texttt{TPDE} without any caching strategy.

\begin{table}[t]
\caption{Cache hit rate of different caching strategies  in \tool{} (DuckDB) on JOB.}\label{tab:cache_hit_rate}
\resizebox{.8\columnwidth}{!}{
\begin{tabular}{llll}
\hline\hline
Cache Strategy & Strict & Parametric & Template \\ \hline
Cache Hit Rate & 23.2\% & 29.4\%     & 49.6\%   \\ \hline\hline
\end{tabular}
}
\end{table}

For a deeper understanding of the impact of caching strategies on compilation time, we count the cache hit rate for all caching strategies with both \tool{} (DuckDB) and \tool{} (PostgreSQL) on both JOB and DSB benchmarks. We observe the same trends, so we only report the results for \tool{} (DuckDB) on JOB, as shown in Table~\ref{tab:cache_hit_rate}. 
The \texttt{template cache} achieves the highest hit rate, at $49.6\%$, while the \texttt{strict cache} hits the least, at $23.2\%$.
In detail, the cache hit rate changes across different external DBMS engines due to the different behavior of their optimizers, and changes across different benchmarks because of different sub-query patterns. But the hit rates are identical with different compiler backends, because the compiler backend performs after the cache check and has no effect on it, as shown in Figure~\ref{fig:arch}.

\smartpara{Conclusion}
All caching strategies amortize the compilation time, with the \texttt{template cache} improving the most. However, the compilation of \texttt{TPDE} is already fast and not the bottleneck, leaving little room for caching strategies to improve it. For the compiler backend where compilation is the bottleneck, like \texttt{LLVM-4OPT}, the \texttt{template cache} amortizes the compilation time significantly.

\begin{figure}[!t]
    \centering
    \includegraphics[width=.8\linewidth]{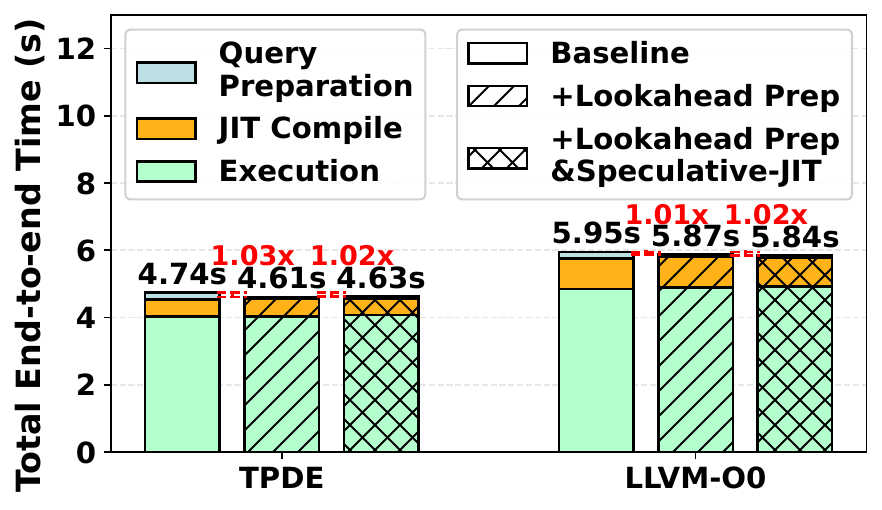}
    \caption{RQ4: Performance effect of compilation/execution pipelining in \tool{} (DuckDB) on the JOB.
    }
    \label{fig:q4_3}
\end{figure}

\subsubsection{Performance Effect of Pipelining}\label{eval:pipelining}
\tool{} proposes two pipelining strategies, including \texttt{lookahead preparation} and \texttt{speculative JIT}. To evaluate their performance effect, we compare performance breakdown by incrementally applying these two strategies with the \texttt{TPDE}, \texttt{LLVM-O0}, and \texttt{LLVM-4OPT} compiler backends. 
We observe that pipelining strategies show the same message with \texttt{TPDE} and \texttt{LLVM-4OPT}, which is different from \texttt{LLVM-O0}. Thus, we only report the numbers with \texttt{TPDE} and \texttt{LLVM-O0}.

\smartpara{Overall: end-to-end}
Figure~\ref{fig:q4_3} shows the performance breakdown with different pipelining strategies. For the \texttt{TPDE} compiler backend, \texttt{lookahead preparation} only gives a $1.03\times$ end-to-end speedup. However, by adding \texttt{speculative JIT}, \tool{} suffers a slight slowdown compared to \texttt{lookahead preparation} only.
On the other hand, both \texttt{lookahead preparation} and \texttt{speculative JIT} incrementally improve \texttt{LLVM-O0}.

\smartpara{Overall: query preparation and compilation}
Then we explore how much \texttt{lookahead preparation} and \texttt{speculative JIT} contribute to query preparation time and compilation separately.
The \texttt{lookahead preparation} reduces the query preparation time by $3.10\times$. All compiler backends share the same strategy, so the preparation speedups are identical.
\texttt{Speculative JIT} reduces the compilation time by $1.08\times$ on \texttt{TPDE}, $1.05\times$ on \texttt{LLVM-O0}, and $1.03\times$ on \texttt{LLVM-4OPT}.

\smartpara{Drilldown}
\tool{} applies the pipelining strategies by extracting one thread from the thread pool for the background compilation. This means that the performance loss in the main process resulting from the absence of one thread must be offset by the performance gains through pipelining strategies. Otherwise, it causes an end-to-end slowdown. With the \texttt{lookahead preparation}, \tool{} can always pick the correct first sub-query from the next query, hiding the query preparation time and the first sub-query's compilation time, as shown by the speedup for both \texttt{TPDE} and \texttt{LLVM-O0} in Figure~\ref{fig:q4_3}. However, \texttt{speculative JIT} might predict the next sub-query incorrectly without knowing the exact intermediate result from the current sub-query, which is being executed in the main process. 
It is interesting to observe that \texttt{speculative JIT} slows down \tool{} with the \texttt{TPDE} backend, as the compilation savings are outweighed by the execution loss with one fewer thread.

\begin{table}[!t]
\caption{The speculative JIT correct/ready rate in \tool{} (DuckDB) on the JOB benchmark. Correct rate means \tool{} chooses the next sub-query correctly, but it may take longer to compile after the main process finishes. Ready rate means the next sub-query compiles before the main process finishes.
}\label{tab:spec_jit_rate}
\resizebox{.75\columnwidth}{!}{
\begin{tabular}{lll}
\hline\hline
Compiler Backend & Correct Rate & Ready Rate \\ \hline
TPDE             & 5.6\%        & 2.3\%      \\ \hline
LLVM-O0        & 5.6\%        & 2.9\%      \\ \hline\hline
\end{tabular}
}
\vspace{-0.5cm}
\end{table}

To understand why \texttt{speculative JIT} yields minimal performance improvement, we count the correct rate and ready rate in Table~\ref{tab:spec_jit_rate}. \texttt{TPDE} and \texttt{LLVM-O0} share the same correct rate of $5.6\%$, because different compiler backends do not affect the pipelining process. The low correct rate mainly comes from changes in the query plan with cardinality updates.
On the other hand, the ready rate of \texttt{LLVM-O0} is larger than that of \texttt{TPDE}, which is because \texttt{LLVM-O0} has a longer execution time for each sub-query, providing a larger slot for the next sub-query's compilation.
Due to the fact that \texttt{speculative JIT} slows performance with the default compiler backend, \texttt{TPDE}, we disable it when measuring with the \texttt{TPDE} backend. However, one potential future work is exploring a better AQP strategy to increase the correctness rate for \texttt{speculative JIT}.

\smartpara{Conclusion}
\texttt{Lookahead preparation} speeds up \tool{} by hiding the query preparation time and the first sub-query's compilation time by intertwining with the execution in the main process. On the other hand, \texttt{speculative JIT} slows down performance because of a low correct rate.

\subsection{RQ5: Performance Effect of the Bi-directional Storage Layer}\label{eval:storage}
In this section, we aim to answer \textbf{RQ5} on how the bi-directional storage affects performance in \tool{}. \tool{} introduces the \texttt{zero copy} and \texttt{mode bridge}, which we measure them separately in Section~\ref{eval:zero-copy} and \ref{eval:mode-bridge}.

\begin{figure}[!t]
    \centering
    \includegraphics[width=\linewidth]{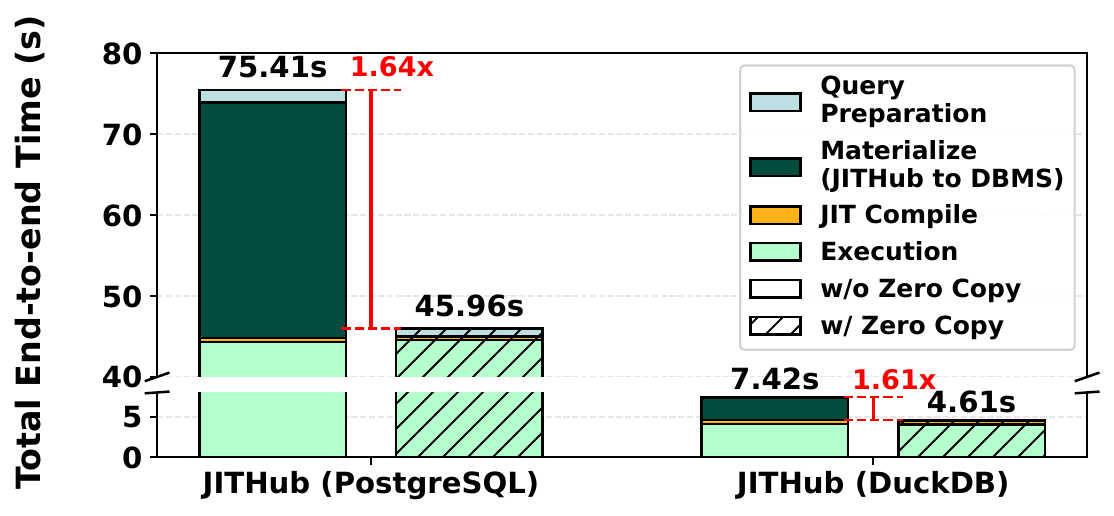}
    \caption{RQ5: Performance effect of zero copy on the JOB.}
    \label{fig:q5_1}
\end{figure}

\subsubsection{Performance Effect of Zero Copy}\label{eval:zero-copy}
\tool{} employs \texttt{zero copy} to avoid the overhead of sending intermediate results to the external DBMS's storage. We measure the performance with \tool{} (PostgreSQL) and \tool{} (DuckDB) on both JOB and DSB and observe the same results. However, the mechanisms behind PostgreSQL and DuckDB are different, so we report results of both engines on JOB.

\smartpara{Overall}
Figure~\ref{fig:q5_1} shows the performance comparison with/without \texttt{zero copy} in \tool{}'s integration of PostgreSQL and DuckDB. The two external DBMS engines have different storage media, where PostgreSQL stores base tables and temporary tables on disk, but DuckDB stores them in memory. Despite the different storage between PostgreSQL and DuckDB, \texttt{zero copy} brings a significant speedup for both engines, at around $1.6\times$, demonstrating its effectiveness for different DBMSs with various storage media.

\smartpara{Conclusion}
\tool{}'s \texttt{zero copy} improves performance by skipping the materialization overhead of the intermediate results for both on-disk DBMS (PostgreSQL) and in-memory DBMS (DuckDB), indicating its portability to diverse database engines with different storage media.

\subsubsection{Performance Effect of Mode Bridge}\label{eval:mode-bridge}
\begin{figure}[!t]
    \centering
    \includegraphics[width=\linewidth]{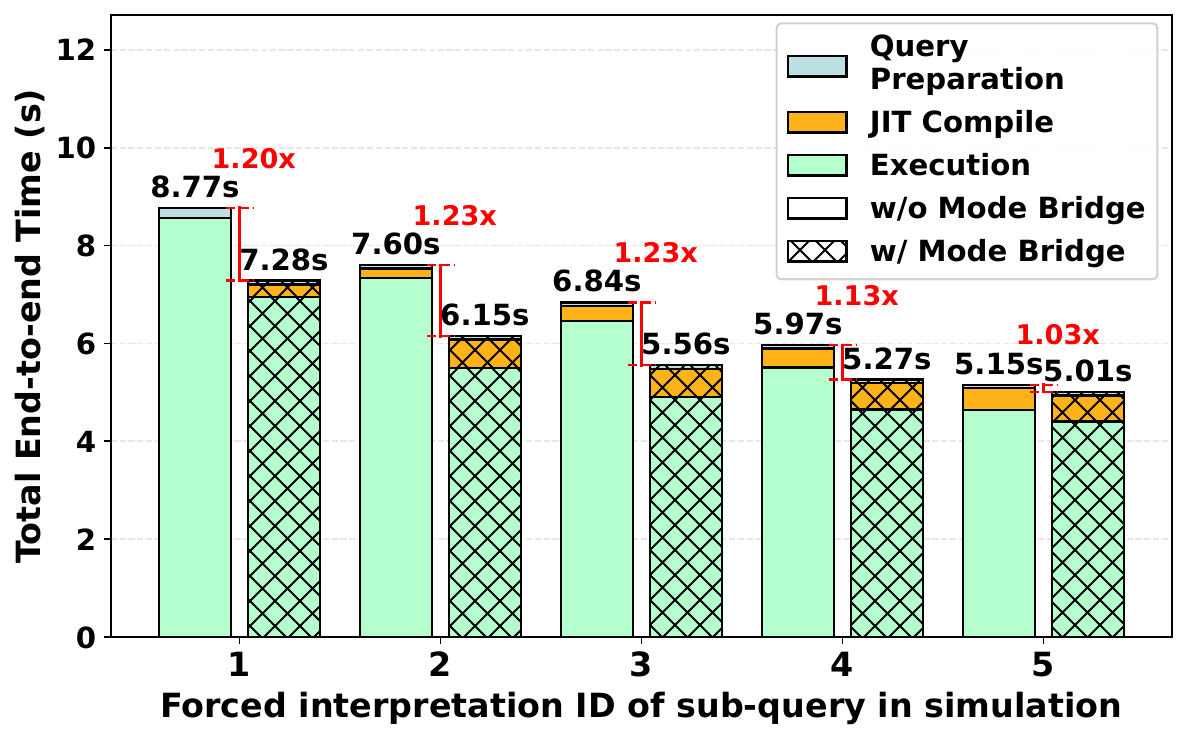}
    \caption{RQ5: Performance effect of the mode bridge in \tool{}~(DuckDB) on JOB. We specify which subquery must be interpreted to simulate the fallback when a subquery cannot be JIT-compiled.}
    \label{fig:q5_2}
\end{figure}

When a sub-query compilation failure occurs, \tool{} has to fall back to executing this sub-query in the external DBMS. \tool{} employs \texttt{mode bridge} to transmit the interpreted intermediate result of the sub-query to \tool{}'s bi-directional storage, so that the subsequent sub-queries can continue to be compiled. In \tool{}, we support the JIT compilation of all sub-queries. To simulate the effect of \texttt{mode bridge}, we force sub-queries to be interpreted, from the first to the fifth, as shown in Figure~\ref{fig:q5_2}. Then we measure the performance comparison with/without the \texttt{mode bridge}. We observe the same takeaway with all configurations, so we only report the result in \tool{} (DuckDB) on JOB.

\smartpara{Overall}
Figure~\ref{fig:q5_2} shows the performance comparison with/without \texttt{mode bridge}, where the x-axis is the sub-query ID of forced fallback interpretation. \texttt{Mode bridge} gains up to $1.23\times$ speedup.

\smartpara{Drilldown}
With a deeper analysis, we make the following observations. First, both execution time and end-to-end time with/without \texttt{mode bridge} decrease as the forced interpretation ID increases. 
The reason for the improvement in \tool{} without \texttt{mode bridge} is that interpretation is slower than native code execution. With earlier sub-queries forced to be interpreted, more sub-queries have to be interpreted.
For \tool{} with \texttt{mode bridge}, its behavior depends on the AQP's split strategy, which decides which sub-query has a larger effect on the end-to-end performance.
Second, we observe that the end-to-end performance gap between \tool{} with/without \texttt{mode bridge} shows a trend of reducing as the forced interpretation ID increases. As the sub-query ID increases, the difference in the number of sub-queries executed via interpretation versus compilation decreases.

\smartpara{Conclusion}
\texttt{Mode bridge} improves performance when the fallback occurs. The earlier the fallback occurs, the greater the performance improvement it delivers.

%% file: related_work.tex
\section{Related Work}\label{sec:related_work}

JIT compilation and data-centric code generation have been adopted by many DBMSs in academia and industry~\cite{neumann2021evolution, kurapov2023analytical}. However, no utilization of fresh statistics, long compilation times, and engineering complexity with difficult maintenance remain serious issues.


Research has combined AQP with JIT compilation for updating statistics, but it targets the full-query level and uses AQP strategies different from those \tool{} uses.
Permutable Compiled Queries (PCQ)~\cite{menon2020permutable} uses sample-based AQP to refine the query plan with a dynamic feedback loop. Unlike \tool{}, PCQ compiles the whole query once and permutes the compiled object by dynamically reordering filters, hash aggregations, and hash joins with lightweight hooks.
Dynamic Blocks~\cite{schmidt2022efficiently} applies an idea similar to PCQ's by adopting the routing-based AQP from Eddies~\cite{avnur2000eddies}, which avoids re-invoking the query optimizer and switching between execution pipeline candidates while evaluating the whole query. Based on a routing-based execution mechanism, Dynamic Blocks, integrated into Umbra, uses different block-level code templates and decides which code segment to compile and execute at runtime. 

A vast amount of research has emerged for reducing compilation time. 
HyPer~\cite{neumann2011efficiently} introduces a technique that dynamically switches from interpretation to compilation to amortize compilation overhead~\cite{kohn2018adaptive}.
Baumstark et al.~\cite{baumstark2023adaptive} apply this idea to graph databases.
PostgreSQL~\cite{postgresql_jit} addresses the compilation overhead by compiling only expressions, with the tradeoff of less-than-fully optimized compilation.
Umbra~\cite{kersten2021tidy, neumann2020umbra} introduces fast single-pass optimization and a new compiler backend to minimize compile time. 
Funke et al.~\cite{funke2022low} design a lightweight intermediate representation, Flounder IR, for faster compilation, by integrating machine-level code generation with query compilers.
Amazon Redshift~\cite{armenatzoglou2022amazon, govindaraju2026fastcompose} implements optimizations to reduce compilation time, including SIMD-vectorized and zone-mapped scans, Bloom filters, prefetching, operator pre-compilation, etc. 
Incremental Fusion~\cite{wagner2024incremental} unifies vectorized interpretation and JIT-compiled execution by generating a specific vectorized interpreter in its compilation engine, enabling dynamic switching between the two.
\tool{} amortizes compilation latency through fine-grained caching and pipelining strategies.

Meanwhile, prior work has also explored the portability of the query compiler's designs.
DBLAB/LB~\cite{shaikhha2016architect,shaikhha2018building} proposes using a stack of multiple domain-specific languages (DSLs) at different levels of abstraction. Lowering and transforming between different DSL layers make the query compiler easier to build and extend. 
LingoDB~\cite{jungmair2022designing, ladner2150maintainable, jungmair2023declarative} designs a layered query compilation stack based on MLIR and moves query optimization into the query compiler to leverage existing DBMS optimization infrastructure. Nautilus~\cite{grulich2024query} provides an interpretation-based operator interface, enabling developers to implement a DBMS engine using imperative \texttt{C++} code with a familiar experience.
SDQL.py~\cite{shahrokhi2023building, shahrokhi2023efficient} introduces an efficient query engine embedded in Python by leveraging SDQL~\cite{shaikhha2022functional} as the intermediate language, enabling developers to do debugging in Python. HiPy~\cite{jungmair2024hipy} extracts query processing semantics from Python code, while PyTond~\cite{shahrokhi2024pytond} and Hojabr~\cite{shaikhha2025hojabr} translate such computations to SQL.
Unlike these, \tool{}'s portability benefits from the SQL interface with the external DBMS and bi-directional storage for data transmission between the DBMS engine and the internal JIT runtime. 

%% file: conclusion.tex
\section{Conclusion}\label{section:conclusion}
This paper presents \tool{}, a portable query compilation framework that uses runtime statistics to drive adaptive optimization and code generation. 
\tool{} co-designs AQP and JIT to exploit fresh statistics from sub-query execution via AQP and accelerate execution with JIT while amortizing compilation.
Based on the evaluation, we observe that \tool{} accelerates end-to-end time of PostgreSQL by $3.05\times$ (on JOB) and $1.65\times$ (on DSB), and DuckDB by $2.05\times$ (on JOB) and $1.08\times$ (on DSB), improving both execution time and compilation time. 
Among these, the main speedup comes from leveraging runtime statistics for adaptive query compilation.
The evaluation shows \tool{}'s effectiveness across different DBMS engines and benchmarks.
Specifically, for queries with complex joins like JOB, we saw pronounced improvement.

For portability, \tool{}'s engine-agnostic compiler and the bi-directional columnar storage keep the integration effort low. Our experience integrating \tool{} with DuckDB and PostgreSQL indicates that a new DBMS can be supported with around $2K$ LoC.

However, one limitation of \tool{} is the AQP strategy it uses, which affects the quality of runtime statistics and pipelining's ability to amortize compilation latency. In this paper, we evaluate \tool{} with the AQP strategy from \AQPHub{}.
The flexibility to choose different AQP strategies guides future work toward designing AQP algorithms better suited to JIT.

\balance

%% file: appendix.tex
\clearpage
\begin{appendices}

\section{Performance Effect of Runtime Statistics Optimizations for Interpretation and JIT Separately}
\label{appendix}

\begin{figure}[!t]
    \centering
    \includegraphics[width=.7\linewidth]{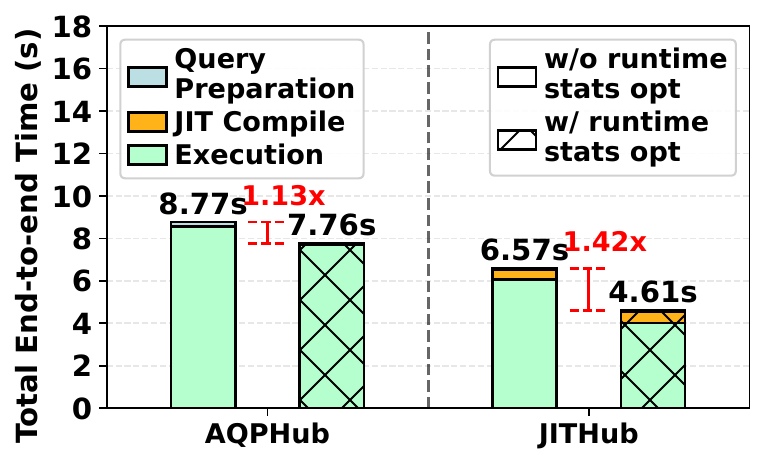}
    \caption{Performance effect comparison of runtime statistics optimization for the interpretation path, \AQPHub{} (DuckDB), and JIT path, \tool{} (DuckDB), on JOB.}
    \label{fig:q3_1}
\end{figure}

In this section, we compare the performance effect of runtime statistics optimization to interpreters and query compilers. As we described in Section~\ref{section:adaptive-compilation}, \tool{} employs \statcol{} to collect runtime statistics after each sub-query's execution, then it applies \texttt{per-row guard}, \texttt{block skip}, and \texttt{existence pre-check} to filter out known unmatched rows based on runtime values (i.e., ranges). This idea, in theory, can be applied to database interpreters as well. We extend \AQPHub{} with these runtime statistics optimizations and evaluate their effect in Figure~\ref{fig:q3_1}. We find the same behavior for both JOB and DSB, so we only report the numbers on JOB here.

\smartpara{Overall}
We observe execution speedup with runtime statistics optimizations for both \AQPHub{} and \tool{}, where \tool{} improves more. This reveals that using runtime statistics to prevent unmatched rows before the actual probe accelerates the execution for both interpreters and query compilers. However, query compilers gain a greater improvement in this process.

\smartpara{Drilldown}
We dig in to understand why \tool{} benefits more than \AQPHub{} from runtime statistics optimizations. First of all, \tool{} uses a row-at-a-time execution mode, but \AQPHub{} uses DuckDB's vectorized executor. By applying the runtime statistics optimizations, \tool{} inserts the guard checking inside the loop, as shown in Algorithm~\ref{fig:example-probe-code}. This makes it naturally well-suited for checking the range of probe keys row by row.
Then it uses the LLVM toolchain to optimize it into a few native instructions.
On the other hand, \AQPHub{}'s runtime statistics optimization requires a separate scalar loop before the vectorized execution, breaking the tight and compiler-friendly loops. Second, \tool{} compiles the optimizations into native code, avoiding extra function calls in the hot path of the probe process, as we mentioned in Section~\ref{adaptive-compilation:runtime-guided}. But \AQPHub{} has the overhead of virtual function calls during runtime.

\smartpara{Conclusion}
Figure~\ref{fig:q3_1} shows that both the \AQPHub{} and \tool{} benefit from runtime statistics optimizations. However, \tool{} gains a greater improvement because the row-by-row execution mode of \tool{} is naturally more suitable for row-level optimizations than the vectorized interpretation of \AQPHub{}, and \tool{}'s compilation eliminates the virtual function call overhead.

\end{appendices}